\documentclass[12pt]{article}
\usepackage[margin=1in]{geometry}
\usepackage{setspace}
\usepackage[utf8]{inputenc}
\usepackage[T1]{fontenc}
\usepackage{lmodern}
\usepackage{float}
\usepackage{graphicx}  %
\usepackage{amsmath}
\usepackage{color}
\usepackage{amsmath}
\usepackage{amsthm}
\usepackage{amsmath}
\usepackage{amsfonts}
\usepackage{subfigure}
\usepackage{amssymb}
\usepackage{color}
\usepackage{graphicx}  %
\usepackage[backend=biber,bibstyle=authoryear,citestyle=authoryear-comp,sortcites=false,natbib=true,maxcitenames=2,maxbibnames=99,uniquename=false,uniquelist=false,dashed=false]{biblatex}

\usepackage{hyperref} %

\hypersetup{colorlinks = true, %
	    linkcolor = red, %
	    urlcolor = blue,%
            citecolor = blue} %
            
\title{Subjective Team Evaluation with Expectations-Based Loss-Averse Agents}
\newtheorem{theorem}{Theorem}[section]

\newtheorem{lemma}[theorem]{Lemma}

\newtheorem{assumption}{Assumption}[section]

\newtheorem{proposition}{Proposition}
\theoremstyle{plain}
\newtheorem{claim}{Claim}
\newcommand{\D}{\Delta}
\newcommand{\E}{\mathbb{E}}

\begin{document}
\author{Kaiwei Zhang\thanks{Department of Economics, Pennsylvania State University. Email: kqz5253@psu.edu. I thank Nageeb Ali, Shanglyu Deng, Qiang Fu, Wojciech Olszewski, Ernesto Rivera Mora, and Zenan Wu for helpful comments. I gratefully acknowledge support from the President Fund for Undergraduate Scientific Research (2019) and the Meiling Excellent Award for Scientific Research Talent (2021) at Peking University. All errors are my own.}}
\date{December 23, 2026}
\maketitle

\begin{abstract}

\medskip
Subjective team performance evaluation favors tournaments because the principal can reward one agent with funds that would otherwise be burned when the other performs poorly. I show how expectations-based loss aversion changes this trade-off. When agents' reference distributions adjust to effort, a risky payment after a low evaluation can be worse than nothing and thus deter shirking. The other agent then plays two roles. When he also fails, funds otherwise burned can finance this payment, and his signal is the randomization device that makes it risky. Relative, joint, and independent evaluation can each be optimal, even when agents produce independently.


\end{abstract}

\newpage

\newpage
\section{Introduction}\label{sec:intro_revised}

Many firms pay bonuses out of a discretionary pool whose division depends on the principal's assessment of each agent. Such assessments capture aspects of performance that no contractible measure records. But when only the principal observes performance, she has an incentive to understate it if she can keep whatever she does not pay out. Credibility then requires the principal's total outlay to be independent of her report \citep{Macleod2003}. Essentially, she commits to a pool in advance and burns any unallocated funds. This deadweight loss is inevitable under \emph{independent performance evaluation}, where each agent's pay depends only on his own signal.

Team evaluation reduces this loss even when agents produce independently. When two agents share a pool, the principal can use the bonus one agent forfeits to reward the other. The agents thus act as budget breakers for each other \citep{Rajan2006}. This logic yields a \emph{winner-take-all} wage scheme. An agent who is the only one to receive a high evaluation signal takes the entire pool, the agents split it if both receive high signals, and the principal burns the pool only when both receive low signals. Under \emph{relative performance evaluation}, an agent benefits from the other agent's low signal, whereas under \emph{joint performance evaluation}, he benefits from the other agent's high signal. Among all wage schemes, winner-take-all, as one form of relative performance evaluation,  minimizes the bonus pool needed to induce effort from risk-averse agents.

In practice, an agent with a low signal may still receive a bonus, and even the only agent with a high signal may receive just a share of the pool. Why would a principal pay a bonus to an agent with a low signal? When she does, should he receive it when the other agent receives a high signal or when both agents receive low signals?

This paper shows how expectations-based loss aversion can rationalize these departures from winner-take-all. I use the solution concept of \emph{choice-acclimating personal equilibrium} (CPE) introduced by \citet{Kozesgi2007}. Under CPE, an agent's reference distribution adjusts to the effort he actually chooses. My main result is the following.

\bigskip
\textbf{Main Result:} Even when agents produce independently, relative, joint, and independent evaluation can each be optimal.

\bigskip
This paper makes two further contributions. The first is methodological. I introduce the Lov\'asz extension, known in decision theory as the Choquet integral \citep[Section~3]{bach2013}, as a tool for solving contracting problems with loss-averse agents. I assign to each set of signal profiles the incentive created by a bonus paid exactly on that set. The incentive created by any wage scheme is then the Lov\'asz extension of this set function. Because this extension is piecewise linear in wages, the search for an optimal contract reduces to comparing finitely many wage schemes, although the incentive need be neither concave nor convex in wages. The same representation applies under alternative equilibrium concepts and when a participation constraint is added. The second is to identify a role for team evaluation beyond budget breaking: the other agent's signal supplies wage risk that can punish a low signal without enlarging the bonus pool.

Two observations drive the main result. First, a lottery that pays only nonnegative amounts can serve as a punishment following a low signal. Second, under subjective evaluation, the principal can use the other agent's signal to provide this lottery at no additional cost.

A loss-averse agent may turn down a free lottery ticket. Suppose it pays $M$ or $0$ with equal probability. Under standard expected utility, an agent accepts the ticket no matter how risk averse he is. Under CPE, accepting the ticket gives him something to lose. If he accepts it, he compares his winnings with an independent draw from the same lottery. A psychological loss of $M$ (when the realized payoff is $0$ and the reference point is $M$) is then just as likely as a gain of $M$ (when the realized payoff is $M$ and the reference point is $0$), but the loss carries more weight. For a sufficiently loss-averse agent, the psychological loss may offset the expected payoff of $M/2$. The principal can then use such lotteries as a punishment following a low signal. 

The second point can then be easily seen by considering the winner-take-all wage scheme, in which the principal burns the entire pool if both agents receive low signals. Suppose she instead splits the pool equally after a bad tie. From an agent's perspective, if he receives a low signal, he either gets 0 (when the other agent receives a high signal) or half of the bonus pool (when the other agent also receives a low signal). This uncertainty may create greater disutility than receiving zero for sure and can thus be used as a punishment.

Similarly, conditional on receiving a high signal, the agent may receive either half or all of the bonus pool, and this wage risk may weaken his incentive to exert effort. Hence, even moderate loss aversion can make winner-take-all suboptimal. For a given pool, though winner-take-all maximizes the monetary return to effort, it exposes the agent to wage risk after a high signal while guaranteeing him a constant payoff after a low signal. When one agent receives a high signal and the other receives a low signal, transferring part of the bonus from the former to the latter may outperform winner-take-all. Such a transfer makes wage realization more stable conditional on a high signal and less stable conditional on a low signal, while leaving the bonus pool unchanged. This modification supports joint evaluation: the low signal agent gets some payment when the other agent receives a high signal, but gets nothing when both agents receive low signals.

To isolate the role of this psychological effect in contract design, consider the case in which loss aversion is strong enough that the psychological incentive dominates the monetary incentive. In this case, the principal can always choose an optimal contract with just two wage levels. Under such a contract, an agent with a high signal receives half the pool for sure. An agent with a low signal may receive either zero for sure or a binary lottery between zero and half the pool, depending on the evaluation technology. The wage scheme can then be relative, joint, or independent. 

This analysis turns on a second role for team evaluation. Besides acting as a budget breaker, the other agent serves as a randomization device. In Section~\ref{subsec_random}, I illustrate this role by asking what lottery the principal would choose if she hired a single agent and could randomize freely. The optimal stochastic contract has only two possible wage realizations. After a high signal, the agent receives the full bonus. After a low signal, he receives a binary lottery between zero and the full bonus.
Under strong loss aversion, the principal can choose an optimal team contract by selecting the two-level contract that comes closest to implementing this optimal individual stochastic wage scheme.

The role of wage risk depends on how the agent's expectations respond to his effort choice. Under CPE, the agent's wage distribution also serves as the distribution of his reference points, so as the lottery example shows, the dispersion in wage scheme imposes a psychological cost that can be used to provide incentives. I consider two alternative ways of forming the reference point to clarify why this adjustment matters. 

Section~\ref{subsec:fixed-net-reference} considers a fixed reference point \citep{kahneman1979prospect} that the principal cannot influence through contract design. I show that every optimal contract is relative. Although the principal may still pay both agents after a bad tie, the payment serves to protect an agent who exerted effort against a loss arising from the cost of effort. Section \ref{subsec:PEPPE} considers an alternative equilibrium concept, \emph{personal equilibrium} (PE) \citep{Kozesgi2009}. Under PE, the principal can influence the agent's reference distribution through the contract, but a unilateral deviation in effort leaves it unchanged. I show that winner-take-all is then uniquely optimal. By contrast, under CPE, the contract determines how the agent's reference distribution changes with his effort choice, which is what allows wage risk to serve as a punishment.

The remainder of the paper is organized as follows. Section~\ref{sec:literature} reviews the literature. Sections~\ref{section:Model SetUp} and~\ref{section:Model Analysis} present and solve the model. Section~\ref{section:Discussion} studies alternative reference points and stochastic payments. Appendix \ref{appendix:layer} contains all the proofs of results, and Appendix \ref{appendix_PC} extends the model by adding participation constraint under the assumption that the outside option provides a constant utility of 0. 
\section{Related Literature}\label{sec:literature}

Commitment makes subjective evaluation credible, but at the cost of burning money. When only the principal observes performance, she is tempted to understate it to save on wages. Credibility can come from repeated relationships \citep{baker1994subjective,levin2003relational,fuchs2007contracting,chan2011} or, as in this paper, from commitment: the principal's total outlay must not depend on her report, so money not paid to the agent is burned or paid to a third party \citep{Macleod2003}. Later work reduces this loss with forced distributions of ratings, public signals, self- and peer evaluations, and stochastic payments \citep{zabojnik,bester2016subjective,deb2016,cheng2021,lang2023stochastic}, or with bonus pools in which agents act as budget breakers \citep{baiman1995,Rajan2006,rajan2009,budde2023}.

A lottery after a low evaluation remains valuable even when the principal's realized cost is fixed. \citet{lang2023stochastic} shows that credibility only requires the principal's \emph{expected} cost to be independent of her report, so a lottery after the worst evaluation can punish a risk-averse agent without burning money. I keep the requirement of \citet{Macleod2003} that the realized agency cost be fixed, as with a bonus pool budgeted in advance.

Expectations-based loss aversion lets the principal punish with wage risk rather than with low pay. Following \citet{kahneman1979prospect}, agents are loss averse, and following \citet{Kozesgi2006,Kozesgi2007,Kozesgi2009}, their reference point is their rational expectations. Under choice-acclimating personal equilibrium, a lottery can be worse than each of its outcomes \citep{Kozesgi2007}, a feature that a designer can exploit \citep{riveramora2025information}. With loss-averse agents and objective evaluation, optimal contracts use binary bonuses \citep{Herweg2010}, lotteries after bad signals \citep{ho2025stochastic}, and joint evaluation even when outcomes are independent \citep{daido2013loss,Daido2016}. Unlike in \citet{Daido2016}, relative evaluation and payments after a bad tie, funded by money that would otherwise be burned, can be optimal here.

In this paper, budget breaking and dispersion aversion, rather than common shocks or helping, determine how an agent's pay depends on the other agent. In the theory of team incentives, relative evaluation filters common shocks \citep{holmstrom1982moral,green1983comparison}, joint evaluation encourages helping or is sustained by peer sanctions \citep{itoh1991incentives,che2001optimal}, and with independent outputs pay should depend only on own output \citep{holmstrom1982moral}. In my model, productions are independent. Work on loss aversion in contests studies equilibrium effort \citep{gill2010fairness,dato2018tournaments,fu2022expectations} and optimal prizes \citep{sisak2009multiple}, which become more equal as loss aversion rises \citep{ryvkin2024psychology}. I instead derive the prize structure from the principal's credibility constraint, and strong loss aversion likewise favors less extreme rewards.

Because the evidence on loss aversion is mixed, I characterize optimal contracts for every degree of loss aversion and for several reference points. Experiments support reference-dependent effort and choice \citep{abeler2011reference,karle2015loss,dreyfuss2022expectations}, but tests of expectations as reference points are mixed \citep{Gotte2019}, and estimated loss aversion varies widely \citep{wang2017impact,xie2018loss}. Section~\ref{section:Discussion} studies alternative reference points.
\section{Model set up}  
\label{section:Model SetUp}
\paragraph{Effort and Wage.} Consider the moral hazard model in which a risk-neutral principal hires a team consisting of two symmetric agents. Agent $i=1,2$ chooses a binary effort level $a_i\in \{0,1\}$ (0 for shirking and 1 for working hard) at the cost of $d\cdot a_i$. We assume the production is independent, so each agent's outcome depends only on his own effort level: $Q_i\in \{H,L\}$ and $P(Q_i=H\mid a_i)=q_{a_i}$. The Monotone Likelihood Ratio Property (MLRP) requires $q_1>q_0$, implying that a higher effort level should correspond to an increased probability of good performance. Let $\Delta q=q_1-q_0>0$ represent the accuracy of supervision signals. Moreover, the production $(Q_1,Q_2)$ is subjective as in \citet{Macleod2003}: it's only observable to the principal. To make her report credible, the principal commits to a bonus pool and pays agent $i$ a wage $w^i_{ab}$ when $(Q_1,Q_2)=(a,b)$. 

I focus on the symmetric wage scheme (that is, $w^1_{ab}=w^2_{ba},\forall (a,b)\in\{H,L\}^2$) and write $w_{ab}=w^1_{ab}$. In the baseline model, this is without loss of optimality (Lemma~\ref{lemma:IPE_RPE_JPE_enough}). I maintain the same restriction in the extensions. Moreover, I impose Assumption \ref{assumption:monotone} which means a higher signal will always lead to a (at least weakly) higher income. Without this assumption, the optimal wage scheme may reward only failure. \footnote{For example, when $\eta(\lambda-1)=5$, the optimal symmetric scheme satisfying only Assumption \ref{assumption:limited} is $(0,0,M,0)$ for $(q_1,q_0)=(0.1,0)$ and $(0,0,M,M/2)$ for $(q_1,q_0)=(0.9,0.8)$. Under such schemes, an agent receives nothing after a high signal and works only to avoid the lottery that follows a low signal.}
\begin{assumption}[Monotone]
	$w_{Hj}\ge w_{Lj}, \forall j \in \{H,L\}$.
 \label{assumption:monotone}
\end{assumption}

As in the literature, I also assume limited liability.\footnote{Since shirking is costless, in the absence of loss 
aversion, limited liability and incentive compatibility 
jointly guarantee the ex ante participation constraint (PC) when 
the outside option is zero. This implication need not hold 
under loss aversion. \citet{Daido2016} assume that the PC 
is nonbinding in their two-agent model, while 
\citet{riveramora2025information} abstract from the PC in their  characterization of implementable allocations. In the main text I also drop the PC and keep limited liability instead. Under loss 
aversion, the distribution of the outside option matters in addition to its expected value, and there is no a priori reason to assume that it is degenerate. However, for completeness,  I apply the same methods and examine the case of a deterministic outside option of zero in Appendix~\ref{appendix_PC}.} That is, the principal cannot ask for a payment from the agents when they fail.
\begin{assumption}[Limited Liability]
	$w_{ij}\ge 0, \forall (i,j) \in \{H,L\}^2$.
 \label{assumption:limited}
\end{assumption}

\paragraph{Utility.} The principal is risk neutral, and the principal seeks to minimize the subjective bonus pool cost needed to incentivize both agents to choose $a=1$. Agent $i$'s utility from realized wage $w$, reference wage $r$, and effort $a_i$ is assumed to be:\footnote{The baseline uses linear consumption utility to isolate loss aversion. Lemma~\ref{lemma:benchmark_RPE}  shows that conventional risk aversion alone preserves the winner-take-all contract.}
\[
\pi(w,r,a_i)=w-a_i d+\mu(w-r),
\]
 For a wage difference $z$, define
\[
\mu(z)=
\begin{cases}
\eta z, & z\geq 0,\\
\eta\lambda z, & z<0,
\end{cases}
\qquad \eta\geq 0,\quad \lambda\geq 1.
\]
Here $\eta$ is the weight on gain--loss utility, and $\lambda$ is the relative weight on losses. Throughout the paper, I use $\delta_x$ to denote a lottery that pays $x$ always, and use $p\delta_x+(1-p)\delta_y$ to denote a binary lottery that pays $x$ with probability $p$ and pays $y$ with probability $1-p$. For lotteries $F$ and $H$ and $p\in[0,1]$, $pF+(1-p)H$ denotes the compound lottery that draws from $F$ with probability $p$ and from $H$ otherwise. 
 
\paragraph{Solution Concept.}
I now describe how the reference wage distribution is formed. In the baseline model, I use the choice-acclimating personal equilibrium (CPE) introduced in \citet{Kozesgi2007}. CPE is appropriate when agents commit to their effort choices well before wages are realized, so that their reference distributions have time to adjust to the chosen effort levels.

Formally, fix an effort profile $(a_1,a_2)$. Let $G_1(a_1,a_2)$ be the wage distribution for agent 1. The wages $w_{HH}^1,w_{HL}^1,w_{LH}^1,w_{LL}^1$ occur with probabilities
\[
\big(q_{a_1}q_{a_2},\ q_{a_1}(1-q_{a_2}),\ (1-q_{a_1})q_{a_2},\ (1-q_{a_1})(1-q_{a_2})\big).
\]
Fixing the distribution $R_1\sim G_1(a_1, a_2)$, if agent 1 chooses action $a_1'$, he gets
\[U_1(a_1';a_1,a_2)
=\mathbb E[\pi(W_1,R_1,a_1')]
 =\mathbb E[W_1]-a_1'd+\mathbb E[\mu(W_1-R_1)]\]
where $W_1\sim G_1(a_1',a_2)$ and $R_1$ is an independent draw from $G_1(a_1,a_2)$. In words, an agent evaluates a unilateral deviation using the wage distribution induced by the new effort profile as the reference distribution.

We say an effort profile $(a_1^*,a_2^*)$ is a CPE if
\begin{align}
U_1(a_1^*;a_1^*,a_2^*) &\geq U_1(a_1';a_1',a_2^*)
    &&\text{for every }a_1'\in\{0,1\},\\
U_2(a_2^*;a_1^*,a_2^*) &\geq U_2(a_2';a_1^*,a_2')
    &&\text{for every }a_2'\in\{0,1\}.
\end{align}

\paragraph{Principal's Problem}
The principal seeks to implement $(1,1)$. Under symmetry, it suffices to check the incentive constraint for agent 1. By the definition of CPE, the incentive constraint is
\begin{equation}
U_1(1;1,1)\geq U_1(0;0,1). \tag{CPE-IC}
\label{eq:cpeic}
\end{equation}
 Since the performance evaluation is a subjective signal raised by the principal, the principal should set an optimal bonus pool with size $M$ and commits an assignment rule between two agents based on the evaluations \citep{Macleod2003,Rajan2006}. When evaluation profile $(a,b)$ is realized and $w_{a,b}+w_{b,a}<M$, the remaining bonus $M-w_{ab}-w_{ba}$ must be burned to prevent the principal from under-reporting agents' signals on purpose. Hence, the optimization problem of the principal can be rewritten as:
\begin{equation}
\tag{P1}\label{equation:Goal_Program}
\begin{aligned}
\min_{w}\quad & \max\{2w_{HH},\, w_{HL}+w_{LH},\, 2w_{LL}\} \\
\text{subject to}\quad & U_1(1;1,1)\ge U_1(0;0,1), \\
& w_{HH}\ge w_{LH}, \\
& w_{HL}\ge w_{LL}, \\
& w_{i,j}\ge 0 \quad \forall (i,j)\in\{H,L\}^2.
\end{aligned}
\end{equation}

I classify possible wage schemes into three categories based on the literature. I say a wage scheme $w$ is Joint performance evaluation (JPE) if $(w_{HH}^1,w_{LH}^1)>(w_{HL}^1,w_{LL}^1)$ \footnote{We say vector $a>b$ if $a_k\ge b_k$ for any dimension $k$ and strict at least one dimension.}. In words, an agent benefits from his partner's good performance. I say a wage scheme $w$ is Relative performance evaluation (RPE) if $(w_{HH}^1,w_{LH}^1)<(w_{HL}^1,w_{LL}^1)$: an agent benefits from his partner's bad performance. RPE is also called tournament in the literature, and specifically, the commonly seen ``winner-take-all'' structure is one of the RPE. I say a wage scheme $w$ is Independent performance evaluation (IPE) if $(w_{HH}^1,w_{LH}^1)=(w_{HL}^1,w_{LL}^1)$. In this case, though the wage scheme for one agent is allowed to depend also on the other agent's performance, the principal chooses not to do so, hence each agent's wage scheme purely depends on his own outcome. 

There are other forms of wage schemes. For example, an agent benefits from his partner's good performance if his own outcome is H, but benefits from his partner's bad performance if his own outcome is L. However, the following lemma confirms that in the two-agent case, with Assumption~\ref{assumption:monotone}, we can focus only on these three possible wage schemes.\footnote{Lemma~\ref{lemma:IPE_RPE_JPE_enough} does not extend to larger teams. Suppose there are three agents, $\eta(\lambda-1)=2$, $q_1=1/2$, and $q_0=0$. An optimal symmetric contract pays each agent one third of the pool after a high signal. After a low signal, he receives one third of the pool if the other two agents receive the same signal, and nothing otherwise. This contract is neither independent, joint, nor relative. It is strictly better than any symmetric IPE, JPE, or RPE contract at inducing effort for a given bonus pool.}
\begin{lemma}
	In the two-agent case with Assumptions~\ref{assumption:monotone} and~\ref{assumption:limited}, there exists an optimal wage scheme that is symmetric. Moreover, this scheme can be chosen to be one of IPE, JPE and RPE.
 \label{lemma:IPE_RPE_JPE_enough}
\end{lemma}
\section{Model Analysis}
\label{section:Model Analysis}

\subsection{Benchmark: Risk Aversion versus Loss Aversion}
\label{section:benchmark}
I start with the benchmark and let the agent 1's utility be $u(w,a_1) = m(w)-a_1d$, where $m$ is continuous, increasing, and concave. The gain--loss term is shut down by setting $\eta=0$. Notice that absent loss aversion, an agent always accepts the lottery that rewards $M/2$ with  probability $p$ and $M$ with the remaining probability $1-p$, and this acceptance holds for all $M>0,p\in (0,1)$ and for all concave $m(\cdot)$. In words, such a lottery is always taken as a reward for a risk averse agent without loss aversion. Moreover, any risk averse agent prefers this lottery to a constant payment of $M/2$. On the other hand, a constant 0 is always the worst wage scheme the agent can get under limited liability, so a constant 0 is used to punish low outcomes. 

I now illustrate how team incentives work under subjective evaluation. Suppose the principal initially uses independent wage schedules, paying each agent \(P\) after an \(H\) signal and zero after an \(L\) signal. If agent 1 receives an \(L\) signal, the principal must burn the \(P\) earmarked for that agent to preserve the credibility of the evaluation. Under a team contract, the principal can instead pay this amount to agent 2 if agent 2 receives an \(H\) signal, and burn it if agent 2 also receives an \(L\) signal. This reallocation strictly strengthens agent 2’s incentive to choose \(a_2=1\) by increasing the reward for success while leaving the wage after failure at zero. This argument, together with the preceding observations about lotteries, confirms the ``winner-take-all'' logic and yields the following lemma.

\begin{lemma}
\label{lemma:benchmark_RPE}
When the agent has no loss aversion, then for all concave $m(\cdot)$, a winner-take-all contract $(w_{HH},w_{HL},w_{LH},w_{LL})=(M/2,M,0,0)$ minimizes the principal's bonus pool.
\end{lemma}

\begin{proof}
Holding agent 2's effort fixed at one, agent 1's incentive constraint is
\[
q_1\bigl[m(w_{HH})-m(w_{LH})\bigr]
+(1-q_1)\bigl[m(w_{HL})-m(w_{LL})\bigr]
\geq \frac{d}{\Delta q}.
\]
For any fixed pool $M$, the budget constraints imply $w_{HH}\leq M/2$ and $w_{HL}\leq M$, while limited liability implies $w_{LH},w_{LL}\geq 0$. Since $m$ is increasing, the left-hand side is maximized by the highest feasible wages after a high signal and the lowest feasible wages after a low signal. The contract $(M/2,M,0,0)$ attains all four bounds at once and satisfies monotonicity. Hence it implements high effort at every pool size at which any feasible contract does. By continuity of $m$, it also implements high effort at the smallest such pool.
\end{proof}

\subsection{Loss Aversion with Expectations-Based Reference Dependent Preferences}
I return to linear consumption utility to isolate the effect of expectations-based loss aversion.

Notice that not all wage schemes are feasible, where I say a wage scheme $w$ is feasible if $w$ fits CPE-IC as equality and $$\max \{2w_{HH},w_{HL}+w_{LH},2w_{LL}\}<\infty$$  

As in standard contract setup, not all wage schemes are feasible. For example, a wage scheme that does not depend on the agent's own signal, like $w=(0,\frac{M}{2},0,\frac{M}{2})$ is always infeasible since it provides no incentive for hard work. I then say a wage scheme $w$ dominates another wage scheme $w'$ if 
$$\max \{2w_{HH},w_{HL}+w_{LH},2w_{LL}\}<\max \{2w'_{HH},w'_{HL}+w'_{LH},2w'_{LL}\}, \forall q_1,q_0$$

Notice that CPE-IC is invariant to adding a constant to all four wages.  Hence, under the constraint of limited liability, it's without loss of optimality to focus on wage scheme $w$ such that
\[\min\{w_{HH},w_{HL},w_{LH},w_{LL}\}=0.\]
If all four wages were positive, the principal could subtract the lowest wage from each of them and reduce the bonus pool without affecting CPE-IC.

Lemma \ref{lemma:eight_feasible} narrows the search for an optimal wage schedule to five candidates. Among eight feasible schemes, three are dominated, and each of the remaining five is optimal for some parameter values. I use numerical subscripts to distinguish schedules within the same evaluation category, and use $RPE^*$ to represent the ``winner-take-all'' form studied in the benchmark. I emphasize the division of bonus pool $M$ in Table \ref{ALL_wage_scheme} and different wage schemes have different $M$ value, which depends on primitive $(q_1,q_0,\eta,\lambda)$. I provide the formula for $M$ of each wage scheme in Appendix~\ref{appendix:layer}. 

\begin{lemma}
	There are eight feasible wage schemes in total (see table \ref{ALL_wage_scheme}). Moreover, among these eight feasible wage schemes, only those whose $\min\{w_{HL},w_{HH}\}>0$ are not dominated.
 \label{lemma:eight_feasible}
\end{lemma}

\begin{table}[H]
	\centering
	\begin{tabular}{|c|c|c|}
		\hline 
		wage scheme & wage vector & dominated \\
		\hline 
		$IPE$ & ($\frac{M}{2}$,$\frac{M}{2}$,0,0) & No\\
		\hline 
		$JPE_1$ & ($\frac{M}{2}$,$\frac{M}{2}$,$\frac{M}{2}$,0) & No \\
		\hline 
		$JPE_2$ & ($\frac{M}{2}$,0,0,0) & Yes\\
		\hline 
		$RPE_1/RPE^*$ & ($\frac{M}{2}$,M,0,0) & No\\
	
		\hline 
		$RPE_2$ & ($\frac{M}{2}$,M,0,$\frac{M}{2}$) & No \\
		
		\hline 
		$RPE_3$ & ($\frac{M}{2}$,$\frac{M}{2}$,0,$\frac{M}{2}$) & No\\
		\hline 
		$RPE_4$ & (0,$M$,0,$\frac{M}{2}$) & Yes \\
		\hline 
		$RPE_5$ & (0,$M$,0,0) & Yes \\
		\hline 
	\end{tabular} 
	\caption{All the feasible wage schemes}
	\label{ALL_wage_scheme}
\end{table}
I take $JPE_2$ as an example to illustrate why it's dominated. Under $JPE_2$, the agents split the bonus pool only when both succeed, and in all other cases the bonus pool is burnt. In risk aversion benchmark, this wage scheme is dominated by $RPE^*$, since when only one agent succeeds, the principal can allocate the burnt bonus pool to the succeeding agent. Switching the lottery $p\delta_{M/2}+(1-p)\delta_0$ to $p\delta_{M/2}+(1-p)\delta_M$ always provides incentives to risk averse agents. However, as we have pointed out at the beginning of this section, it may weaken the incentives of loss-averse agents. $JPE_2$ is actually dominated by $(\frac{M}{2},\epsilon, 0,\epsilon)$ for small $\epsilon$. Holding the bonus pool fixed, raise both \(w_{HL}\) and \(w_{LL}\) by a small amount \(\varepsilon>0\). This gives the agent an extra \(\varepsilon\) whenever the other agent receives a low evaluation, regardless of the agent's own evaluation. This adjustment hence leaves monetary incentives unchanged. However, this adjustment narrows the wage gap after a high evaluation from \(M/2\) to \(M/2-\varepsilon\) and introduces a wage gap of \(\varepsilon\) after a low evaluation, and hence provide incentive from the psychological term. 

It's also worth noticing that two more forms of RPE are undominated. Compared to the ``winner-take-all'' structure $RPE^*$, $RPE_2$ splits the bonus pool when both agents perform badly instead of burning the whole bonus pool. This is a relative structure since the losing agent only gets $M/2$ when the other agent also loses, and the succeeding agent gets $M/2$ more when the other agent loses. $RPE_3$ reduces the payment of winning at H outcome by a half but also provides a half of the bonus when both fail, hence it's also a relative structure.

To compare different contracts, we fix the bonus pool $M$ and study how the division affects incentives. For $\pi\in \{JPE_1, IPE, RPE^*,RPE_2, RPE_3\}$, let 
\[\tilde{\pi}(w) = U_1(1;1,1)-U_1(0;0,1)+d\]

\subsubsection{Optimal Contract}
Define
\begin{align*}
z_1&=-1+q_1\eta(\lambda-1)+(1-q_1)(1-q_1-q_0)\eta(\lambda-1),\\
z_2&=(1-2q_1)\big[(1-q_1-q_0)\eta(\lambda-1)-1\big],\\
z_3&=-1+(1-q_1-q_0)\eta(\lambda-1)+q_1(2-q_1-q_0)\eta(\lambda-1),\\
z_4&=1-(1-q_1)\eta(\lambda-1)-q_1(1-q_1-q_0)\eta(\lambda-1).
\end{align*}

\begin{figure}[H]
	\centering    %
	\subfigure[$\eta(\lambda-1)=0.7$] %
	{
		\begin{minipage}{7cm}
			\centering          %
			\includegraphics[scale=0.3]{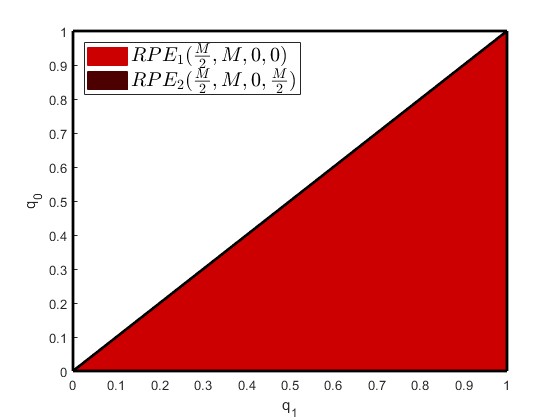}  %
			\label{070}
		\end{minipage}
	}		
	\subfigure[$\eta(\lambda-1)=0.85$] %
	{
		\begin{minipage}{7cm}
			\centering      %
			\includegraphics[scale=0.3]{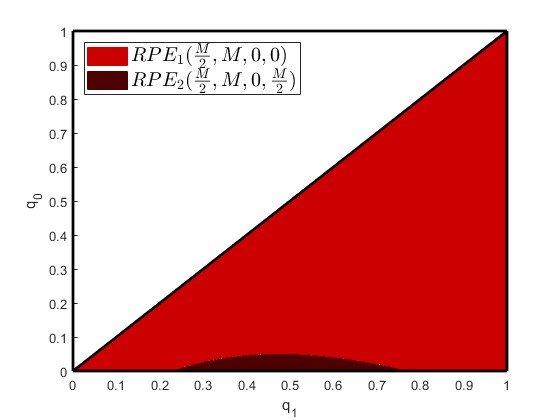}   %
			\label{085}
		\end{minipage}
	}		
	\subfigure[$\eta(\lambda-1)=0.9$] %
	{
		\begin{minipage}{7cm}
			\centering      %
			\includegraphics[scale=0.3]{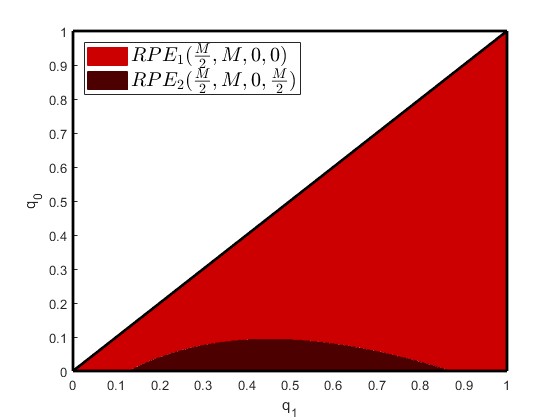}   %
			\label{090}
		\end{minipage}
	}
	\subfigure[$\eta(\lambda-1)=1$] %
	{
		\begin{minipage}{7cm}
			\centering      %
			\includegraphics[scale=0.3]{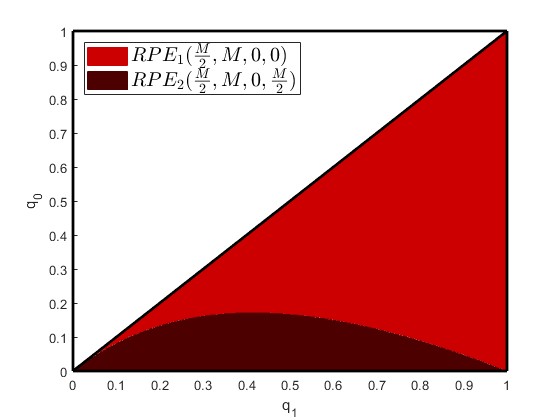}   %
			\label{100}
		\end{minipage}
	}	
	\caption{$\eta(\lambda-1)\le1$} %
	\label{fig1}  %
\end{figure}

I first introduce  Proposition \ref{proposition:0_1} and provide the characterization of optimal contract when the level of loss aversion is low (i.e. $0<\eta(\lambda-1)<1$).\footnote{The threshold of 1 has a simple interpretation. Under CPE, the utility from a nonnegative random wage with distribution $F$ is $\int_0^\infty g(1-F(x))\,dx$, where $g(p)=[1-\eta(\lambda-1)]p+\eta(\lambda-1)p^2$. When $\eta(\lambda-1)\le1$, $g$ is increasing on $[0,1]$, and the representation is a special case of the dual theory of \citet{yaari1987}. When $\eta(\lambda-1)>1$, $g$ is decreasing and negative near zero. Preferences then violate first-order stochastic dominance (that is, the agent may prefer $X$ over $Y$ when $X\prec_{FOSD} Y$), and a lottery over nonnegative wages can be worse than receiving zero for sure.}
\begin{proposition}
	When $\eta(\lambda-1)<0.8$, $RPE_1$ type is always optimal. And when $0.8<\eta(\lambda-1)<1$, $RPE_1$ type is optimal when $z_3<0$, otherwise $RPE_2$ type is optimal. The result is shown in figure \ref{fig1}.
 \label{proposition:0_1}
\end{proposition}

When $\eta(\lambda -1)<0.8$, the monetary incentive dominates the psychological incentive and the winner-take-all form remains optimal. However, when $0.8<\eta(\lambda -1)<1$, a new form of RPE, $RPE_2$, may be optimal when $q_1\approx 0.5$ and $q_0\approx 0$, as seen in the dark red region in panel (b)-(d) in Figure \ref{fig1}. 
The following equation is insightful to compare $RPE_2$ and $RPE^*$:
\begin{equation}
	\begin{aligned}
&\tilde{\pi}(RPE_2)-\tilde{\pi}(RPE^*) \\
&\quad=\frac{M}{2}\Delta q(1-q_1)
\biggl[
\underbrace{\eta(\lambda-1)\bigl[1-q_1-q_0+q_1(2-q_1-q_0)\bigr]}_{\text{psychological incentive gain}}
-\underbrace{1}_{\text{monetary incentive loss}}
\biggr].
\end{aligned}
\label{eq_1}
\end{equation}

Compared to $RPE^*$, $RPE_2$ splits the bonus pool when both agents get L. 
Doing so trades off the monetary incentive decrease (since it sets a higher expected payment when one agent fails) and the psychological incentive increase (since it provides an unstable wage scheme conditional on failure: either get 0 or get $M/2$, depending on the other agent's performance). As confirmed in Equation \eqref{eq_1}, $RPE_2$ has a monetary incentive loss but a psychological gain from expectations-based loss aversion. The gain part is proportional to the level of loss aversion measured by $\eta(\lambda-1)$.  

Notice that the psychological term is proportional to 
\[
1-q_1-q_0+q_1(2-q_1-q_0)
=1+q_1(1-q_1)-q_0(1+q_1).
\]
For any given $q_1$, the expression decreases with $q_0$: a lower $q_0$ increases the probability of getting L outcome when an agent shirks, and $RPE_2$ imposes a psychological punishment to $L$ by providing an unstable wage scheme. At $q_0=0$, it is maximized at $q_1=1/2$, where the other agent's evaluation is most uncertain. It's because the bad-tie payment also narrows the wage gap between a high evaluation and the outcome in which both agents receive low evaluations. When $q_0=0$, only an agent who exerts effort can receive a high evaluation, so this reduction in wage dispersion only benefits the agent who takes high effort.  Thus, the switch from $RPE^*$ to $RPE_2$ yields the largest gain in psychological incentives per unit of monetary incentives forgone when $q_0=0$ and $q_1=1/2$. As in Figure \ref{fig1}, the dark red region emerges first around the point $q_1=0.5,q_0=0$.

To better understand the intuition, I first describe the optimal contract when loss aversion level is high (i.e. $\eta(\lambda-1)>2$). Though experimental evidence supports that some people have high loss aversion in this region, the purpose of this investigation is to show how the principal should use wage dispersion to provide incentives when the psychological effect dominates the monetary effect. 

\begin{proposition}
	When $\eta(\lambda-1)>2$, there always exists an optimal contract with only two wage levels.\footnote{Other optimal contracts may have three wage levels. For example, let $\eta(\lambda-1)=25/11$, $q_1=4/5$, and $q_0=2/5$. Then $z_1>0$, $z_2>0$, and $z_3=0$, so IPE and $RPE_3$ are both optimal. At the same pool $M$, every contract $(M/2,M/2,0,t)$ with $0<t<M/2$ is also optimal because the incentive to exert effort is linear in $t$ on this interval and equal at the two endpoints.}
 \label{proposition:2_inf}
\end{proposition}

\begin{figure}[H]
	\centering    %
	\subfigure[$\eta(\lambda-1)=2$] %
	{
		\begin{minipage}{7cm}
			\centering          %
			\includegraphics[scale=0.3]{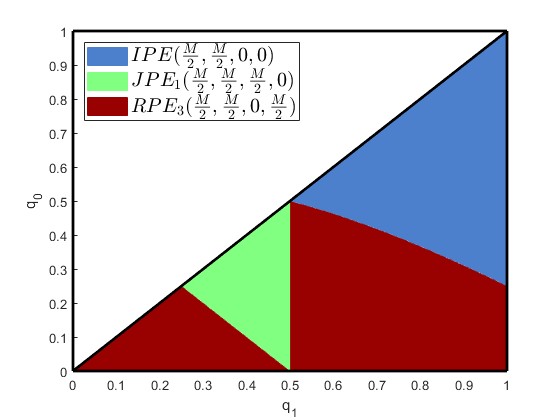}  %
			\label{200}
		\end{minipage}
	}		
	\subfigure[$\eta(\lambda-1)=5$] %
	{
		\begin{minipage}{7cm}
			\centering      %
			\includegraphics[scale=0.3]{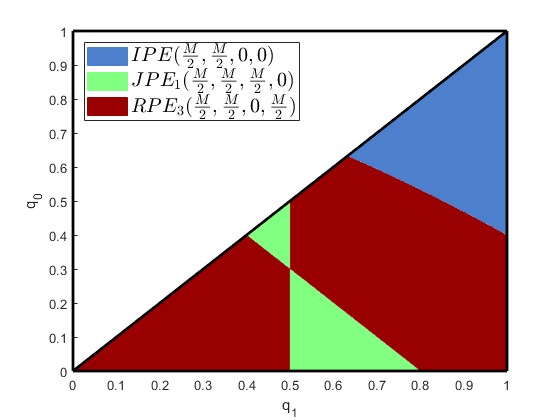}   %
			\label{500}
		\end{minipage}
	}		
	\subfigure[$\eta(\lambda-1)=10$] %
	{
		\begin{minipage}{7cm}
			\centering      %
			\includegraphics[scale=0.3]{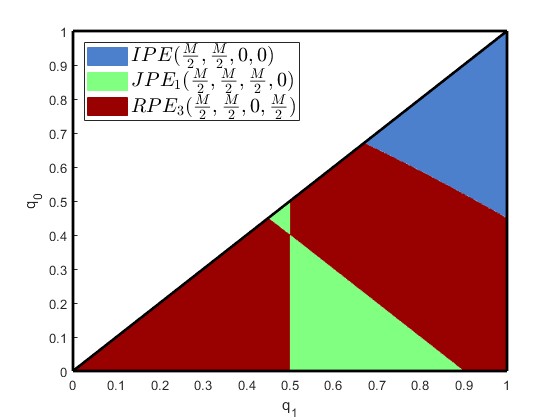}   %
			\label{1000}
		\end{minipage}
	}
	\subfigure[$\eta(\lambda-1)=100$] %
	{
		\begin{minipage}{7cm}
			\centering      %
			\includegraphics[scale=0.3]{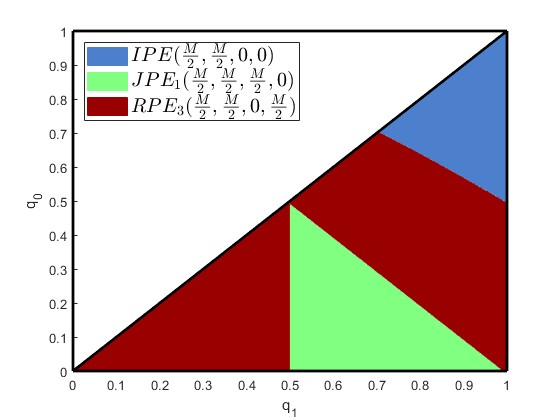}   %
			\label{10000}
		\end{minipage}
	}	
	\caption{$\eta(\lambda-1)\ge 2$} %
	\label{fig_3}  %
\end{figure}

Table \ref{optimal_3} further describes the conditions for each wage scheme to be optimal, and Figure \ref{fig_3} illustrates, where I use red for RPE, green for JPE, and blue for IPE.

\begin{table}[H]
	\centering
	\begin{tabular}{|c|c|c|}
		\hline 
		conditions & wage scheme & wage vector\\ 
		\hline 
		$z_2>0,z_3<0$ & $IPE$ & $(\frac{M}{2},\frac{M}{2},0,0)$\\ 
		\hline 
		$z_2>0,z_3>0$ & $RPE_3$ & $(\frac{M}{2},\frac{M}{2},0,\frac{M}{2})$\\ 
		\hline 
		$z_2<0$ & $JPE_1$ & $(\frac{M}{2},\frac{M}{2},\frac{M}{2},0)$\\ 
		\hline 
	\end{tabular}
	\caption{Optimal wage schemes when $\eta(\lambda-1)>2$}
	\label{optimal_3}
\end{table}

With strong loss aversion, two wage levels suffice. A constant wage gives the agent no incentive to exert effort. Among the candidate contracts, the two schedules with three wage levels both pay the sole succeeding agent the entire pool and pay each agent half the pool when both receive high evaluations. When the psychological effect overwhelms the monetary effect, such a lottery leaves a succeeding agent exposed to the risk depending on the other agent's performance and brings a net loss. Cutting $w_{H,L}$ to half the pool makes pay after success certain. Moreover, two wage levels are enough for the principal to introduce wage risk after failure without enlarging the bonus pool. The principal can pay either zero or half the pool after a low evaluation, depending on the other agent's result, within the same committed budget. The three candidates in Table~\ref{optimal_3} all have this property.

I now briefly discuss the relative advantage for the independent, joint and relative performance from an insurance perspective. When high evaluations are unlikely under either effort choice (i.e. when $q_1,q_0$ are both small, corresponding to the southwest corner of Figure~\ref{fig_3}), bad ties are common. Under \(RPE_3\), an agent who receives a low evaluation still earns half the pool if the other agent also receives a low evaluation. The agent earns zero only when the other agent succeeds. This arrangement provides insurance against joint failure while preserving a loss that the agent can make less likely by exerting effort. Under \(JPE_1\), the insurance covers a different outcome: an agent who receives a low evaluation is paid when the other agent succeeds, while a bad tie goes unpaid. When high evaluations are likely under either effort choice (that is, when both \(q_1\) and \(q_0\) are large, in the northeast corner of Figure~\ref{fig_3}), bad ties are rare. When an agent receives a low evaluation, the other agent has most likely succeeded, so the bad-tie insurance under \(RPE_3\) rarely pays out. The same reason also shows \(JPE_1\) is suboptimal because it provides protection for L by setting high $w_{LH}$ and hurts the incentive to take effort.

Finally, when $\eta(\lambda-1)$ is moderate, all five undominated wage schemes determined by Lemma \ref{lemma:eight_feasible} may be optimal for some $(q_1,q_0)$. This coexistence results from the tradeoff between the monetary incentive (which supports RPE, as discussed in Proposition \ref{proposition:0_1}) and psychological incentive (which supports stable wages and different wage schemes for different $(q_1,q_0)$, as discussed in Proposition \ref{proposition:2_inf}). 

\begin{figure}[H]
	\centering    %
	\subfigure[$\eta(\lambda-1)=1.25$] %
	{
		\begin{minipage}{7cm}
			\centering          %
			\includegraphics[scale=0.3]{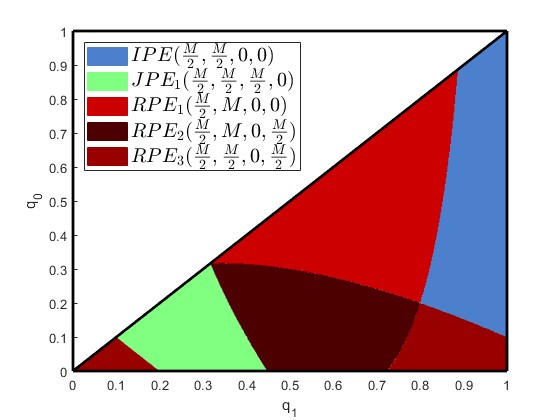}  %
			\label{125}
		\end{minipage}
	}		
	\subfigure[$\eta(\lambda-1)=1.335$] %
	{
		\begin{minipage}{7cm}
			\centering      %
			\includegraphics[scale=0.3]{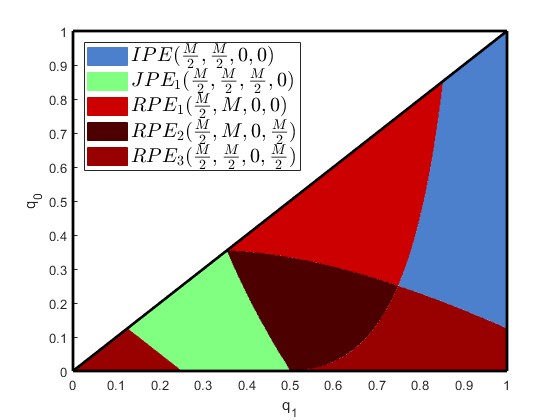}   %
			\label{1335}
		\end{minipage}
	}		
	\subfigure[$\eta(\lambda-1)=1.75$] %
	{
		\begin{minipage}{7cm}
			\centering      %
			\includegraphics[scale=0.3]{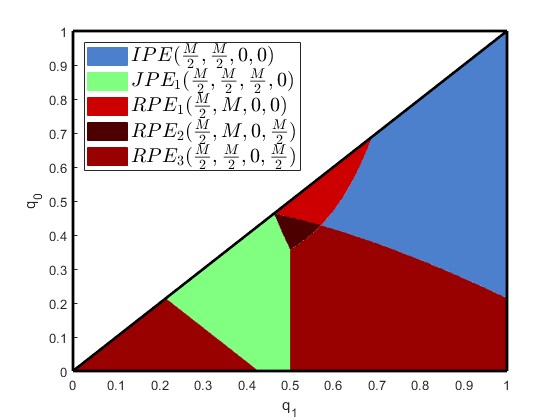}   %
			\label{175}
		\end{minipage}
	}
	\subfigure[$\eta(\lambda-1)=1.9$] %
	{
		\begin{minipage}{7cm}
			\centering      %
			\includegraphics[scale=0.3]{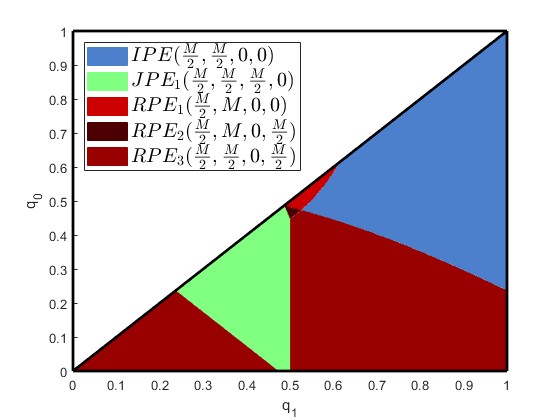}   %
			\label{190}
		\end{minipage}
	}	
	\caption{$1<\eta(\lambda-1)<2$} %
	\label{fig2}  %
\end{figure}

\begin{proposition}
	When $1<\eta(\lambda-1)<2$, all five wage schemes may be optimal for some $(q_1,q_0)$. 
 \label{proposition:1_2}
\end{proposition}
Table \ref{optimal_2} further describes the conditions for each wage scheme to be optimal and Figure \ref{fig2} illustrates.

\begin{table}[H]
	\centering
	\begin{tabular}{|c|c|c|}
		\hline 
		conditions & wage scheme & wage vector\\ 
		\hline 
		$z_1>0,z_3<0$ & $IPE$ & $(\frac{M}{2},\frac{M}{2},0,0)$\\ 
        \hline 
		$z_2<0,z_3>0,z_4<0$ & $JPE_1$ &$(\frac{M}{2},\frac{M}{2},\frac{M}{2},0)$\\ 
        \hline 
		$z_1<0,z_3<0$ & $RPE_1$& $(\frac{M}{2},M,0,0)$\\  
		\hline 
		$z_1<0,z_3>0,z_4>0$ & $RPE_2$ & $(\frac{M}{2},M,0,\frac{M}{2})$\\
		\hline 
		($z_1>0,z_3>0,z_4>0$) or ($z_2>0,z_3>0,z_4<0$) & $RPE_3$&$(\frac{M}{2},\frac{M}{2},0,\frac{M}{2})$ \\
		
		\hline  
	\end{tabular}
	\caption{Optimal wage schemes when $1<\eta(\lambda-1)<2$}
	\label{optimal_2}
\end{table}

I conclude this section by the final observation that, for any given $\eta(\lambda-1)\neq1$, the principal should use RPE when evaluations are sufficiently accurate (i.e., when $q_1\approx 1,q_0\approx 0$).

Consider \(q_1=1-\varepsilon\) and \(q_0=\varepsilon\) for small \(\varepsilon>0\). Since $q_1+q_0=1$, the incentive under IPE is entirely monetary in this case. RPE, on the other hand, can use a rare event (in equilibrium, the other agent rarely receives a low evaluation) to strengthen incentives. The winner-take-all contract \(RPE^*\) raises the sole high performer's prize, increasing the monetary return to effort while introducing wage risk after a high evaluation. The bad-tie payment under \(RPE_3\) instead stabilizes pay under effort and introduces wage risk under shirking, at the cost of weakening monetary incentives. Formally, the incentive differences at a common bonus pool \(M\) are
\[
\begin{aligned}
\tilde{\pi}(RPE^*)-\tilde{\pi}(IPE)
&=\frac{M}{2}\Delta q\,\varepsilon
  \bigl[1-\eta(\lambda-1)(1-\varepsilon)\bigr],\\
\tilde{\pi}(RPE_3)-\tilde{\pi}(IPE)
&=\frac{M}{2}\Delta q\,\varepsilon
  \bigl[\eta(\lambda-1)(1-\varepsilon)-1\bigr].
\end{aligned}
\]
Thus, \(RPE^*\) strictly outperforms IPE when \(\eta(\lambda-1)(1-\varepsilon)<1\), while \(RPE_3\) strictly outperforms IPE when \(\eta(\lambda-1)(1-\varepsilon)>1\). Both advantages vanish as evaluations become perfectly accurate. The comparison between $RPE$ and $JPE$ are symmetric hence omitted. 
\section{Discussion}
\label{section:Discussion}

I have compared the expectations-based loss aversion and risk aversion in Section~\ref{section:Model Analysis}. The key difference between designing the optimal contract for a risk-averse agent and an expectations-based loss-averse agent is illustrated by a lottery choice, that a random lottery which generates non-negative payoffs is always taken by the risk averse agent, but may be rejected by a loss averse agent.

I now examine how the results depend on the formation of the reference point. There are several competing formation assumptions. First, I consider a benchmark of fixed reference point in Section \ref{subsec:fixed-net-reference}, which can represent an agent's break-even standard for judging gains and losses. It is suitable in cases when the project is short and the agent sets reference points (or targets) often. For example, cab drivers set a reference point for their daily income as a target, as studied in \citet{crawfordmeng2011cabdrivers}. Second, I consider a competing equilibrium concept, personal equilibrium (PE) in Section \ref{subsec:PEPPE}, which applies when agents form expectations about their effort plans in advance but can still change their effort shortly before wages are realized. This concept is established in \citet{Kozesgi2009} and is suitable in situations when the agent has set their expectation and has the chance to deviate right before the outcome realizes. Preferred personal equilibrium (PPE) selects the plan with the highest ex ante utility among those that agents are willing to carry out. I also present a result under PPE for comparison.

I also examine the stochastic contracts in section \ref{subsec_random}. Though stochastic payments are not frequently used in reality because no public randomization device is available, this discussion is helpful to understand the advantage of using team evaluations: to create the necessary randomness. 

\subsection{Fixed Reference Point}
\label{subsec:fixed-net-reference}

Suppose that each agent evaluates the net payoff from the job against a target $s\in\mathbb R$, which remains the same whether the agent works, shirks, or rejects the contract. Rejecting the contract yields zero wages and requires no effort. A special and natural case is $s=0$: the agent uses outside option as the target.  
Let $d>0$ and $0\le q_0<q_1<1$. For a fixed target $s$, realized utility is $u(w,a)=w-ad+\mu(w-ad-s)$. As in the baseline, agent 1's wage has distribution $G_1(a_1,a_2)$. Under Assumptions~\ref{assumption:monotone} and~\ref{assumption:limited}, the principal minimizes the bonus pool $M$ subject to
\begin{equation}
\underbrace{\mathbb E_{W_1\sim G_1(1,1)}[u(W_1,1)]}_{\text{work}}
\ge
\underbrace{\mathbb E_{W_1\sim G_1(0,1)}[u(W_1,0)]}_{\text{shirk}}
\tag{Fixed-IC}\label{eq:fixed-net-ic}
\end{equation}
and the pool constraints together with Assumptions~\ref{assumption:monotone} and~\ref{assumption:limited}:
\[
2w_{HH}\le M,\quad w_{HL}+w_{LH}\le M,\quad 2w_{LL}\le M,\quad
w_{Hj}\ge w_{Lj}\ge0\quad(j=H,L).
\]
\eqref{eq:fixed-net-ic} ensures that $(1,1)$ is a Nash equilibrium in this case. Compared to \eqref{eq:cpeic}, team evaluation only affects the wage distribution rather than the reference point distribution. Hence, as we have discussed in Section \ref{section:benchmark}, the agent doesn't have the ``dispersion-aversion'' we have used before. Consequently, in contrast to CPE case, $w_{HL}>w_{HH}>0$ is always taken as a reward for H outcome, hence provides incentive for taking effort. Now I state the main results here. I describe the optimal wage scheme under $s=0$ for comparison of fixed reference point and stochastic reference point, and provide a general lemma which holds for all $s\in \mathbb R$ for completeness.

\begin{lemma}
\label{lemma:fixed_reference_point}
Under Assumptions~\ref{assumption:monotone} and~\ref{assumption:limited}, for every fixed target $s\in\mathbb R$, if the reference point is fixed at $\delta_s$, then there exists $M, x\le y \le M/2$ (at least one inequality is strict), such that the optimal contract is $(M/2, M-x, x, y)$.
Every optimal contract is RPE. 
\end{lemma}

\begin{proposition}\label{prop:fixed-net-zero}
Suppose $s=0$ and the reference point is fixed at $\delta_0$. Let $\Omega_1=(1+\eta)\Delta q/(1-q_1)$, and $\Omega_2=(1+\eta)\Delta q/[q_1(1-q_1)]$, then the unique optimal contract is:
\[
w^*=\begin{cases}
(M/2,M,0,0)       & \eta(\lambda-1)<\Omega_1,\\
(M/2,M,0,d)       & \Omega_1<\eta(\lambda-1)<\Omega_2,\\
(M/2,M-d,d,d)     & \eta(\lambda-1)>\Omega_2.
\end{cases}
\]
\end{proposition}

Lemma~\ref{lemma:fixed_reference_point} and
Proposition~\ref{prop:fixed-net-zero} show that RPE can be optimal
even when the wage distribution has no effect on the agent's
reference point. At $s=0$, both $w_{L,H}, w_{L,L}$ lie in $[0,d]$, where the
agent's utility under effort is linear. A mean-preserving spread
between these wages therefore carries no additional loss penalty.

Why, then, does the principal sometimes set $w_{LL}>w_{LH}$? Notice that when $s=0$, the shirking agent always pays 0 cost and hence interprets all outcomes as gains, while an agent who exerts effort may get negative utility if the wage outcome is lower than $d$. The asymmetry between gain and loss then requires the principal to cover the cost of effort under L outcomes. 
When both agents receive low evaluations, the principal can cover
their effort costs using funds that would otherwise be burned by setting $w_{L,L}>0$. This observation is entirely from the subjective evaluation. 
When one agent gets L and the other one gets H, each dollar paid
to the failing agent reduces the winner's wage by one dollar. This
difference explains why, as loss aversion increases, the principal
first covers the effort cost in a bad tie and only later covers it
when the other agent succeeds.

\subsection{Personal Equilibrium}\label{subsec:PEPPE}

Suppose the agent forms a plan before choosing effort and can reconsider it before evaluations are realized. The distribution of reference points is then fixed by the equilibrium actions. Since the goal is to support $a_1=a_2=1$ as equilibrium, if agent~1 plans $a_1$ and chooses $a_1'$, we fix the other agent's effort level at 1. So the wage $W_1\sim G_1(a_1',1)$ and reference point $R_1\sim G_1(a_1,1)$ are independent draws. The agent evaluates gains and losses in wages and effort costs separately. His expected utility is
\[
 U_1(a_1';a_1,1)=
 \mathbb E[W_1+\mu(W_1-R_1)]-a_1'd+\mu((a_1-a_1')d).
\]

An action profile $(a_1,a_2)$ is a personal equilibrium (PE) if no agent has a profitable deviation when the reference point has distribution $G_1(a_1,a_2)$. So the IC constraint is:
\begin{equation}
\underbrace{U_1(1;1,1)}_{\text{work as planned}}
\ \ge\ \underbrace{U_1(0;1,1)}_{\text{shirk after planning to work}}
\tag{PE-IC}\label{eq:rewrite-pe}
\end{equation}

Under PE, the principal can influence the agent's reference distribution through the contract, but the distribution remains fixed when the agent deviates from his plan.
\begin{proposition}\label{prop:rewrite-pe}
Under Assumptions~\ref{assumption:monotone} and~\ref{assumption:limited}, with $d>0$ and $0\le q_0<q_1<1$, the unique PE-optimal contract is $(M/2,M,0,0)$, where
\[
M=\frac{2(1+\eta)d}
{\Delta q\,\big[(1+\eta)(2-q_1)+\eta(\lambda-1)q_1(1+(1-q_1)^2)\big]}.
\]
\end{proposition}

An agent may have multiple personal equilibria. Preferred personal equilibrium (PPE) selects the one that gives him the highest ex ante utility. Since this selection compares plans that induce different reference distributions, the principal can again use wage risk to deter shirking.

Holding the other agent's effort at one, working is agent 1's PPE if it is a PE and either (1) shirking is not a PE, or (2) shirking is also a PE but gives him a weakly lower payoff than working. Formally, a contract must satisfy \eqref{eq:rewrite-pe} and at least one of the following conditions:
\begin{align}
U_1(1;0,1)&>U_1(0;0,1),
  \tag{Exclude shirking}\label{eq:rewrite-exclude}\\
U_1(1;1,1)&\ge U_1(0;0,1).
  \tag{Prefer work}\label{eq:rewrite-prefer}
\end{align}
Notice that \eqref{eq:rewrite-prefer} coincides with \eqref{eq:cpeic}.
Because of the strict inequality imposed by \eqref{eq:rewrite-exclude}, I use $\inf$ instead of $\min$. 
The principal's problem is
\begin{equation}
\begin{aligned}
M_{\mathrm{PPE}}=\inf_{M,w}\quad & M\\
\text{subject to}\quad
&\eqref{eq:rewrite-pe}\quad\text{and}\quad
  \big[\eqref{eq:rewrite-exclude}\ \text{or}\ \eqref{eq:rewrite-prefer}\big],\\
&2w_{HH}\le M,\quad w_{HL}+w_{LH}\le M,\quad 2w_{LL}\le M,\\
&w_{Hj}\ge w_{Lj}\ge0\qquad(j=H,L).
\end{aligned}
\tag{P2}\label{eq:rewrite-ppe-program}
\end{equation}

The following proposition shows again all wage forms might be optimal for some parameters.

\begin{proposition}\label{prop:rewrite-ppe}
The solution of \eqref{eq:rewrite-ppe-program} can be IPE, JPE, RPE or none of them. 
\end{proposition}

\subsection{Random Independent Payments}
\label{subsec_random}

Recall from Proposition~\ref{proposition:2_inf} that when $\eta(\lambda-1)$ is sufficiently large, three wage schemes, each with only two wage levels, can be optimal. In all three schemes, $w_{H\cdot}=M/2$, and $w_{L\cdot}$ is either a constant 0 (IPE) or a binary lottery between 0 and $M/2$ (JPE and RPE). To illustrate the intuition behind this result, I return to the CPE setting and consider the case in which the principal can commit to any lottery over the bonus pool. The main takeaway from this exercise is that the other agent can serve as a randomization device in addition to his role as a budget breaker. When the principal is restricted to deterministic payments, the other agent's performance can be used to provide uncertainty that helps reduce the agency cost.

Let
\[
U(F\mid H)=\E\big[W+\mu(W-R)\big],\qquad W\sim F,\ R\sim H\ \text{independently}
\]
be the expected utility of wage lottery $F$ evaluated against reference lottery $H$, and write $U(F):=U(F\mid F)$.

Fix any individual bonus pool, easy to see that optimal contract always pays wage $\delta_M$ after H outcome. Let the wage after $L$ be $\xi M$ with $\xi\sim G$, where $G$ is any distribution on $[0,1]$ drawn independently of everything else. Since $\mu$ is positively homogeneous of degree one, $U$ is homogeneous of degree one in wages, so it's without loss of generality to normalize $M=1$. Agent 1's wage lottery under effort $a\in\{0,1\}$ is
\[
F_a=q_a\delta_1+(1-q_a)G,
\]
and CPE-IC reads $M\,[U(F_1)-U(F_0)]\ge d$. Hence, for a fixed pool, the principal chooses $G$ to maximize
\[
\Pi(G):=\frac{U(F_1)-U(F_0)}{\D q}.
\]

\begin{proposition}\label{prop:random_independent}
Let $\kappa=\eta(\lambda-1)\big(3-2(q_1+q_0)\big)-1$. Among all independent payment schemes that pay $\delta_M$ after $H$:
\begin{enumerate}
\item if $\kappa\le 0$, the unique optimal payment after $L$ is $\delta_0$;
\item if $\kappa>0$, the unique optimal payment after $L$ is $p^*\delta_0+(1-p^*)\delta_M$, where
\begin{equation}
    p^*=1-\frac{\kappa}{2\eta(\lambda-1)(2-q_1-q_0)}\in(0,1)\label{eq:pstar}
\end{equation}
\end{enumerate}
\end{proposition}

So IPE with the deterministic payment $\delta_0$ after $L$ remains optimal within independent schemes when $\kappa\le 0$, i.e. when loss aversion is weak or high evaluations are likely. Otherwise an IPE with an independent stochastic payment after $L$ performs better.

This result has a practical implication. Though the optimal wage scheme characterized in the main text is complex, the analysis of stochastic individual payment yields a simple principle behind the complex  characterization that can guide applications. Formally, Proposition \ref{prop:simulate} says the principal should choose the optimal deterministic team wage scheme that is closest to the optimal stochastic individual ones.
\begin{proposition}\label{prop:simulate}
Suppose $\eta(\lambda-1)>0$ and let
\[
p^*=\min\left\{1,\frac{1+\eta(\lambda-1)}{2\eta(\lambda-1)(2-q_1-q_0)}\right\}.
\]
Consider any two of the three contracts $IPE$, $RPE_3$ and $JPE_1$, and suppose that effort is implementable under both. The first contract requires a strictly smaller bonus pool than the second if and only if its probability of a zero wage after a low evaluation, $p\in\{1,\,q_1,\,1-q_1\}$, is strictly closer to $p^*$. In particular, when $\eta(\lambda-1)>2$, any of these three contracts whose $p$ is closest to $p^*$ is optimal.
\end{proposition}

\newpage

\section{Conclusion}
This paper studies how a principal can use team evaluation to lower the agency cost when evaluations are subjective and agents are loss averse. The central message is that the principal can provide incentives by managing agents' expectations. An agent who may or may not receive a bonus comes to expect it and is disappointed when it does not arrive. The principal can use this disappointment to punish low performance. Conversely, she can reward high performance by making pay more stable rather than by raising it. Because incentives then come from the stability of pay as well as from its level, the principal can sometimes induce effort with a smaller bonus pool than winner-take-all would require.

Team evaluation makes this possible. Because the bonus pool is fixed in advance, the principal can create the necessary randomness at no additional cost by letting one agent's pay depend on the other agent's signal. Each agent thus serves as a randomization device for the other, in addition to his role as a budget breaker. From this perspective, when loss aversion is strong, the choice among independent evaluation, competition, and cooperation depends on the evaluation technology: the principal should choose the form that best approximates the optimal stochastic contract for a single agent. The same logic may help explain why firms pay bonuses to agents with low evaluations, and why a sole high performer does not always take the entire pool.

The method developed here may also be useful beyond this setting. The Lovász extension represents the incentives of a loss-averse agent whenever the set of signal profiles is finite, whatever the joint distribution of signals. It can therefore be applied to larger teams, richer signals, and correlated performance. It also extends to other preferences that evaluate lotteries by distorting probabilities, such as the dual theory of \citet{yaari1987}. I leave these applications for future work.

\newpage
\appendix
\makeatletter
\let\c@proposition\c@theorem
\renewcommand{\theproposition}{\thetheorem}
\@ifundefined{theHtheorem}{}{\renewcommand{\theHproposition}{\theHtheorem}}
\makeatother
\newtheorem{remark}[theorem]{Remark}
\section{\texorpdfstring{Proofs for Sections \ref{section:Model SetUp}, \ref{section:Model Analysis} and \ref{section:Discussion}: a layer representation}{Proofs: a layer representation}}
\label{appendix:layer}

\subsection{Notation}
Throughout this appendix, write $A=\eta(\lambda-1)$ and $\sigma=q_1+q_0$, and let $\mathcal S=\{HH,HL,LH,LL\}$ be the set of states, where the first letter is agent 1's signal and the second is agent 2's signal. For a wage scheme $w$ with pool $M=\max\{2w_{HH},w_{HL}+w_{LH},2w_{LL}\}>0$, let $v=w/M$. I call $M$ the pool, and $v$ the share.

Given that agent 2 works, let $P_a$ denote the distribution of the state $s\in\mathcal S$ when agent 1 chooses $a$:
\begin{align*}
P_a(\{HH\})&=q_aq_1, & P_a(\{HL\})&=q_a(1-q_1),\\
P_a(\{LH\})&=(1-q_a)q_1, & P_a(\{LL\})&=(1-q_a)(1-q_1),
\end{align*}
and, for any subset $B\subseteq\mathcal S$, $P_a(B)=\sum_{s\in B}P_a(\{s\})$. The wage distribution $G(a,1)$ is the image of $P_a$ under $s\mapsto w_s$.

In all optimal contract design problems, the constraints other than IC are standard. 
Let
\[T=\{v\in\mathbb R_+^4:v_{HH}\le\tfrac12,\quad v_{LL}\le\tfrac12,\quad
v_{HL}+v_{LH}\le1,v_{Hj}\ge v_{Lj},\forall j\in \{H,L\} \}\]
be the polytope of $v$ satisfying Assumption~\ref{assumption:monotone} and \ref{assumption:limited}.
Let
\[
 V(T)=\{v\in T\cap\{0,\tfrac12,1\}^4:\min_s v_s=0\}
\]
denote the vertex set. Since all IC constraints are invariant with a constant shift, when $\min_{s\in\mathcal S} v_s>0$, redefine $w'$ with $w'_s=w_s-M\min_{r\in\mathcal S} v_r$ would still satisfy all constraints and strictly reduce the principal's cost. 

To simplify IC constraints, 
denote \[
c(v) = \frac{U_1(1;1,1)-U_1(0;0,1)+d}
                  {M\Delta q}\]
                  and
\begin{align*}
e_1(v) &= \frac{U_1(1;1,1)-U_1(0;1,1)+(1+\eta)d}
                    {M(1+\eta)\Delta q},\\
e_0(v) &= \frac{U_1(1;0,1)-U_1(0;0,1)+(1+\eta\lambda)d}
                    {M(1+\eta\lambda)\Delta q}
\end{align*}

Then related IC constraints can be written as
$$
\begin{aligned}
U_1(1;1,1)-U_1(0;0,1)&=M\Delta q\,c(v)-d,\\
U_1(1;1,1)-U_1(0;1,1)&=(1+\eta)\big[M\Delta q\,e_1(v)-d\big],\\
U_1(1;0,1)-U_1(0;0,1)&=(1+\eta\lambda)\big[M\Delta q\,e_0(v)-d\big].
\end{aligned}
$$
Where the first line is relevant for \eqref{eq:cpeic} and the other two lines are related with PE and PPE. 
For $0\le u\le1$, let $S_a(u)$ be the probability that agent 1 gets wage realization more than $uM$ when his effort is $a$ and the other agent works:
$$S_a(u)=\Pr(w>Mu\mid w\sim G(a,1))$$
and $$z(u)=[S_1(u)-S_0(u)]/\Delta q$$
For $v\in T$ and $u\in[0,1]$, let $\Theta(v,u)=\{s\in\mathcal S: v_s>u\}$ be the set of states in which the wage share exceeds $u$. Call $B\subseteq\mathcal S$ \emph{monotone} if $LH\in B\Rightarrow HH\in B$ and $LL\in B\Rightarrow HL\in B$. 
 By Assumption~\ref{assumption:monotone}, every $\Theta(v,u)$ is monotone. Since $w_s>Mu$ if and only if $s\in\Theta(v,u)$,
\[
S_a(u)=P_a\big(\Theta(v,u)\big),\qquad z(u)=\frac{P_1\big(\Theta(v,u)\big)-P_0\big(\Theta(v,u)\big)}{\Delta q}.
\]
For $B\subseteq\mathcal S$, define
\[
\Phi(B)=\frac{P_1(B)-P_0(B)}{\Delta q}\Big[1+A\big(P_1(B)+P_0(B)-1\big)\Big].
\]

Consider the wage scheme that pays 0 when $s\not \in D\cup U$, pays $M/2$ when $s\in D$ and pays $M$ when $s\in U$. 

Call a pair $(D,U)$ of subsets of $\mathcal S$ \emph{admissible} if $D$ is monotone, $U\in\{\emptyset,\{HL\}\}$, and $U=\{HL\}$ implies $HL\in D$ and $LH\notin D$. For an admissible pair $(D,U)$, define $v^{D,U}$ as
\[
v^{D,U}_s=\tfrac12\,\mathbf 1\{s\in D\} +\tfrac12\,\mathbf 1\{s\in U\} .
\]
The points $v^{D,U}$ are exactly the points of $T\cap\{0,\frac12,1\}^4$

\begin{lemma}\label{lem:rewrite-coeff}
\begin{align*}
e_1(v)&=\int_0^1 z(u)\left[1+\frac{\eta(\lambda-1)}{1+\eta}S_1(u)\right]du,\\
e_0(v)&=\int_0^1 z(u)\frac{1+\eta+\eta(\lambda-1)S_0(u)}{1+\eta\lambda}\,du,\\
c(v)&=\int_0^1 z(u)\big[1+\eta(\lambda-1)(S_1(u)+S_0(u)-1)\big]du .
\end{align*}
\end{lemma}

\begin{proof}
To derive $e_1(v)$: Working as planned gives an effort-cost term $-d+\mu(0)=-d$. Shirking saves the planned effort cost and gives $\mu(d)=\eta d$. Thus
\begin{align*}
U_1(1;1,1)&=M\mathbb E[W_1+\mu(W_1-R)]-d,\\
U_1(0;1,1)&=M\mathbb E[W_0+\mu(W_0-R)]+\eta d,
\end{align*}
where $\mu(Mx)=M\mu(x)$ for $M>0$. Write $\mu(x)=\eta x-\eta(\lambda-1)(-x)_+$. Subtracting the two lines cancels the common reference term $-\eta M\mathbb E[R]$ and yields
\begin{align*}
&U_1(1;1,1)-U_1(0;1,1)+(1+\eta)d\\
&\quad=M(1+\eta)(\mathbb E[W_1]-\mathbb E[W_0])\\
&\qquad{}+M\eta(\lambda-1)
  \big(\mathbb E[(R-W_0)_+]-\mathbb E[(R-W_1)_+]\big).
\end{align*}
The first line equals $\int_0^1(S_1(u)-S_0(u))\,du$. For the second line, $(R-W_a)_+$ is the length of the interval of thresholds $u$ for which $W_a\le u<R$. Independence gives
\[
\mathbb E[(R-W_a)_+]=\int_0^1 (1-S_a(u))S_1(u)\,du.
\]so the second line equals $\int_0^1 (S_1(u)-S_0(u))S_1(u)\,du$. Dividing by $M(1+\eta)\Delta q$ gives
\[
e_1(v)=\int_0^1 z(u)\left[1+\frac{\eta(\lambda-1)}{1+\eta}S_1(u)\right]du.
\]
For $e_0(v)$ the reference draw has survival function $S_0$. Working after planning to shirk contributes $-d+\mu(-d)=-(1+\eta\lambda)d$, while shirking as planned contributes zero. We can then get the second formula as before. 

Notice $\mathbb E[W_a-R_a]=0$ because they come from the same distribution, hence
\[
\mathbb E[(R_a-W_a)_+]=\int_0^1 S_a(u)(1-S_a(u))\,du
\]the same logic gives the formula for $c$.

\end{proof}

Then Lemma~\ref{lem:rewrite-coeff} gives
\begin{equation}
c(v)=\int_0^1\Phi\big(\Theta(v,u)\big)\,du .
\label{eq:appA_layer}\end{equation}
Since $\Phi(\emptyset)=0$, equation \eqref{eq:appA_layer} says that $c$ is the Lov\'asz extension of the set function $\Phi$ \citep[Proposition~3.1]{bach2013}.

\subsection{Preliminary}

By definition, \eqref{eq:cpeic} reads $M\,\Delta q\,c(v)\ge d$. Program \eqref{equation:Goal_Program} is solved by
\begin{equation}
M_{\rm CPE}=\frac{d}{\Delta q\,\max_{v\in T}c(v)}
\label{eq:appA_M}
\end{equation}
whenever $\max_{v\in T}c(v)>0$. Otherwise, there is no feasible solution. 

Clearly both the problem 
\[\max_{v\in T}c(v)\]
and
\[\max_{(D,U)\text{ admissible}}\big[\Phi(D)+\Phi(U)\big]\]
have a maximum, because the first maximizes a continuous function over a compact set and the second maximizes over a finite set.

\begin{lemma}We have
    \[
\max_{v\in T}c(v)=\tfrac12\max_{(D,U)\text{ admissible}}\big[\Phi(D)+\Phi(U)\big].
\]
Moreover,  If $(D^*,U^*)$ is the only admissible pair attaining this maximum, then $v^{D^*,U^*}$ is the unique maximizer of $c$ on $T$.
\label{lemma:appA_layer}
\end{lemma}

\begin{proof}

Since $\Theta(v^{D,U},u)=D$ for $u<\frac12$ and $\Theta(v^{D,U},u)=U$ for $\frac12\le u<1$, \eqref{eq:appA_layer} gives
\begin{equation}
c\big(v^{D,U}\big)=\tfrac12\big[\Phi(D)+\Phi(U)\big].
\label{eq:appA_vertex}
\end{equation}
Let $(D^*,U^*) \in\arg\max_{(D,U)\text{ admissible}}\big[\Phi(D)+\Phi(U)\big] $.

I first claim that $(\Theta(v,u),\Theta(v,1-u))$ is admissible for every $u\in[0,\frac12)$. Fix $u\in[0,\frac12)$. Since $v_{HH},v_{LL}\le\frac12$ and $v_{LH}\le v_{HH}$, we have $\Theta(v,1-u)\in\{\emptyset,\{HL\}\}$. If $HL\in \Theta(v,1-u)$, then $v_{HL}>1-u>u$, so $HL\in \Theta(v,u)$, and $v_{LH}\le 1-v_{HL}<u$, so $LH\notin \Theta(v,u)$. Together with the monotonicity of $\Theta(v,u)$, this shows that $(\Theta(v,u),\Theta(v,1-u))$ is admissible.

A change of variable of \eqref{eq:appA_layer} gives
\begin{equation}
c(v)=\int_0^{1/2}\Big[\Phi\big(\Theta(v,u)\big)+\Phi\big(\Theta(v,1-u)\big)\Big]\,du,
\label{eq:appA_pair}
\end{equation}
hence
\[
c(v)\le \int_0^{1/2}\Big[ \Phi(D^*)+\Phi(U^*) \Big]\,du,
\]
But on the other hand for $v^{D^*,U^*}\in T$, $\Theta(v^{D^*,U^*},u)=D^*, \Theta(v^{D^*,U^*},1-u)=U^*,\forall 0\le u<1/2$, so 
\[
c(v^{D^*,U^*})=\int_0^{1/2}\Big[\Phi\big(\Theta(v^{D^*,U^*},u)\big)+\Phi\big(\Theta(v^{D^*,U^*},1-u)\big)\Big]\,du=\int_0^{1/2}\Big[\Phi\big(D^*)+\Phi\big(U^*\big)\Big]\,du
\]

Consequently,
\[
\max_{v\in T}c(v)=\tfrac12\max_{(D,U)\text{ admissible}}\big[\Phi(D)+\Phi(U)\big],
\]
and the maximum is attained at $v^{D^*,U^*}$. 

For uniqueness, suppose $(D^*,U^*)$ is the only admissible pair attaining the maximum, and let $v\in T$ satisfy $c(v)=\frac12[\Phi(D^*)+\Phi(U^*)]$. Every other admissible pair gives a value at least $\delta>0$ below the maximum, for some $\delta$, since there are finitely many pairs. Hence, by \eqref{eq:appA_pair}, $(\Theta(v,u),\Theta(v,1-u))=(D^*,U^*)$ for almost every $u\in[0,\frac12)$. Then, for each $s$,
\[
v_s=\int_0^1\mathbf 1\{s\in\Theta(v,u)\}\,du=\int_0^{1/2}\big[\mathbf 1\{s\in D^*\}+\mathbf 1\{s\in U^*\}\big]\,du=v^{D^*,U^*}_s .
\]

\end{proof}

There are nine monotone sets:
\[
\emptyset,\ \{HH\},\ \{HL\},\ \{HH,HL\},\ \{HH,LH\},\ \{HL,LL\},\ \{HH,HL,LH\},\ \{HH,HL,LL\},\ \mathcal S.
\]
For $B\in \{\emptyset, \mathcal S,\{HH,LH\},\{HL,LL\} \}$, 
$P_1(B)=P_0(B)$ and hence $\Phi(B)=0$. For the remaining five sets, $\Phi$ follows by computing $P_a(B)$. For example, $P_a(\{HH,HL\})=q_aq_1+q_a(1-q_1)=q_a$, so $\Phi(\{HH,HL\})=1\cdot[1+A(q_1+q_0-1)]$. This yields
\begin{align*}
\Phi_{\rm I}&:=\Phi(\{HH,HL\})=1-A(1-\sigma),\\
\Phi_{\rm R}&:=\Phi(\{HH,HL,LL\})=q_1\big[1-A(2q_1-1-q_1\sigma)\big],\\
\Phi_{\rm J}&:=\Phi(\{HH,HL,LH\})=(1-q_1)\big[1-A(1-2q_1-\sigma+q_1\sigma)\big],\\
\Phi_{HL}&:=\Phi(\{HL\})=(1-q_1)\big[1-A\big(1-(1-q_1)\sigma\big)\big],\\
\Phi_{HH}&:=\Phi(\{HH\})=q_1\big[1-A(1-q_1\sigma)\big].
\end{align*}

A simple observation for the notions is listed below. All identities follow by expanding the closed forms of $\Phi$ above so the proof is omitted. By \eqref{eq:appA_M} and \eqref{eq:appA_vertex}, the pool needed by a candidate with value $V=\Phi(D)+\Phi(U)>0$ is $M=2d/(\Delta q\,V)$. So a wage scheme that has higher $\Phi$ would dominate the one with lower $\Phi$.

\begin{lemma}\label{lemma:appA_identities}
Let $z_1,\dots,z_4$ be as defined in Section~\ref{section:Model Analysis}. Then
\begin{align*}
&\Phi_{HL}=-(1-q_1)\,z_1,\qquad \Phi_{\rm R}-\Phi_{\rm J}=z_2,\\
&\Phi_{\rm R}-\Phi_{\rm I}=(1-q_1)\,z_3,\qquad \Phi_{\rm R}+\Phi_{HL}-\Phi_{\rm J}=q_1z_4,\\
&\text{(a)}\ \ z_3+z_4=A\,\Delta q,\qquad\text{hence}\qquad \Phi_{\rm I}+\Phi_{HL}-\Phi_{\rm J}=-z_3+A\,q_1\Delta q,\\
&\text{(b)}\ \ \Phi_{\rm R}-\Phi_{HH}=2A\,q_1(1-q_1),\\
&\text{(c)}\ \ \Phi_{\rm I}-\Phi_{HL}=q_1\big[1-A+A(2-q_1)\sigma\big],\\
&\text{(d)}\ \ \Phi_{\rm J}-2\Phi_{HL}=(1-q_1)\big[A(1+q_1-q_0+q_1\sigma)-1\big],\\
&\text{(e)}\ \ q_1\Phi_{\rm J}+(1-q_1)\Phi_{\rm R}=q_1(1-q_1)(2+A\sigma),\\
&\text{(f)}\ \ \Phi_{\rm J}-\Phi_{\rm I}=q_1\Big[A\big((1-\sigma)+(1-q_1)(2-\sigma)\big)-1\Big].
\end{align*}
Moreover, $z_1=-1+A\big(1-(1-q_1)\sigma\big)$, $z_3=-1+A\big(1+q_1(1-q_1)-q_0(1+q_1)\big)$ and $z_4=1-A(1-q_1\sigma)$.
\end{lemma}

I first show that it is without loss of optimality to focus on symmetric wage schemes, as claimed in Lemma~\ref{lemma:IPE_RPE_JPE_enough}. Take any wage scheme with pool $M$ that implements $(1,1)$ and satisfies Assumptions~\ref{assumption:monotone} and~\ref{assumption:limited} for each agent. Let $v^1_{ab}=w^1_{ab}/M$ and $v^2_{ab}=w^2_{ba}/M$, where the first letter is always the agent's own signal. Then $v^1_{ab}+v^2_{ba}\le1$ for all $(a,b)$. The derivation of \eqref{eq:appA_layer} only uses that shares lie in $[0,1]$, so it applies to both agents. A change of variable for agent 2 gives $c(v^1)+c(v^2)=\int_0^1[\Phi(B_1)+\Phi(B_2)]\,du$, where $B_1=\Theta(v^1,u)$ and $B_2=\Theta(v^2,1-u)$ are both monotone. If $ab\in B_1$ and $ba\in B_2$, then $v^1_{ab}+v^2_{ba}>u+(1-u)=1$, a contradiction. Hence $HH$ belongs to at most one of the two sets, and if one of them contains $HL$, then the other does not contain $LH$. Let $V^*=\max_{(D,U)\text{ admissible}}[\Phi(D)+\Phi(U)]$. I now claim that $\Phi(B_1)+\Phi(B_2)\le V^*$. Since $(D,\emptyset)$ is admissible for every monotone $D$, we have $\Phi(D)\le V^*$, and the claim holds if $\Phi(B_1)=0$ or $\Phi(B_2)=0$. Otherwise, both sets are among the five monotone sets listed above whose $\Phi$ is not identically zero. Only $\{HL\}$ among them does not contain $HH$, so one of the two sets, say $B_2$ (the other case is identical), equals $\{HL\}$, and thus $LH\notin B_1$. If $HL\in B_1$, then $(B_1,\{HL\})$ is admissible and the claim follows. If $HL\notin B_1$, then $B_1=\{HH\}$, and Lemma~\ref{lemma:appA_identities}(b) gives $\Phi_{HH}+\Phi_{HL}\le\Phi_{\rm R}+\Phi_{HL}\le V^*$, where the last inequality holds because $(\{HH,HL,LL\},\{HL\})$ is admissible. Adding the two incentive constraints then yields $2d\le M\Delta q\,[c(v^1)+c(v^2)]\le M\Delta q\,V^*$, so $M\ge 2d/(\Delta q\,V^*)$. By \eqref{eq:appA_M} and Lemma~\ref{lemma:appA_layer}, the right-hand side is the smallest pool among symmetric wage schemes, and it is attained by a symmetric scheme.

Now I present the proof for Lemma \ref{lemma:eight_feasible}, which also implies the second part of Lemma \ref{lemma:IPE_RPE_JPE_enough}.
\begin{proof}[Proof of Lemma \ref{lemma:eight_feasible}]
By Lemma~\ref{lemma:appA_layer}, the optimal pool is attained at some $v^{D,U}$ with $(D,U)$ admissible. Hence, there are 8 different candidates listed in Table~\ref{table:appA_candidates} (9-th line is equivalent to 8-th). This generates Table~\ref{ALL_wage_scheme}.
The remaining admissible pairs have $\Phi(D)+\Phi(U)=0$ and therefore cannot satisfy \eqref{eq:cpeic}. For $A>0$,  Lemma~\ref{lemma:appA_identities}(b) shows $JPE_2$ needs a strictly larger pool than $RPE_3$. Clearly $RPE_4$ is dominated by $RPE_5$, and Lemma~\ref{lemma:appA_identities}(c) and (d) shows $RPE_5$ is dominated by $RPE_1$ if $A\le1$, and $RPE_5$ is dominated by $JPE_1$ if $A>1$.

The second part of Lemma~\ref{lemma:IPE_RPE_JPE_enough} directly follows since all wage schemes listed in Table \ref{table:appA_candidates} are one of IPE, JPE and RPE. 

\begin{table}[htbp]
\centering
\begin{tabular}{|c|c|c|c|c|}
\hline
$D$ & $U$ & $v^{D,U}$ & Wage scheme & $V=\Phi(D)+\Phi(U)$\\
\hline
$\{HH,HL\}$ & $\emptyset$ & $(\frac12,\frac12,0,0)$ & IPE & $\Phi_{\rm I}$\\
$\{HH,HL,LH\}$ & $\emptyset$ & $(\frac12,\frac12,\frac12,0)$ & $JPE_1$ & $\Phi_{\rm J}$\\
$\{HH\}$ & $\emptyset$ & $(\frac12,0,0,0)$ & $JPE_2$ & $\Phi_{HH}$\\
$\{HH,HL\}$ & $\{HL\}$ & $(\frac12,1,0,0)$ & $RPE_1$ & $\Phi_{\rm I}+\Phi_{HL}$\\
$\{HH,HL,LL\}$ & $\{HL\}$ & $(\frac12,1,0,\frac12)$ & $RPE_2$ & $\Phi_{\rm R}+\Phi_{HL}$\\
$\{HH,HL,LL\}$ & $\emptyset$ & $(\frac12,\frac12,0,\frac12)$ & $RPE_3$ & $\Phi_{\rm R}$\\
$\{HL,LL\}$ & $\{HL\}$ & $(0,1,0,\frac12)$ & $RPE_4$ & $\Phi_{HL}$\\
$\{HL\}$ & $\{HL\}$ & $(0,1,0,0)$ & $RPE_5$ & $2\Phi_{HL}$\\
$\{HL\}$ & $\emptyset$ & $(0,\frac12,0,0)$ & $\frac12 RPE_5$ & $\Phi_{HL}$\\
\hline
\end{tabular}
\caption{Admissible pairs with non-zero value}
\label{table:appA_candidates}
\end{table}

\end{proof}

By Lemma~\ref{lemma:appA_layer}, $V^*$ is attained by the largest among the five left rows. That is, for all $A\ge0$ and $0\le q_0<q_1<1$,
\[
2\max_{v\in T}c(v)=V^*=\max\Big\{\Phi_{\rm I}+\Phi_{HL}^+,\ \Phi_{\rm R}+\Phi_{HL}^+,\ \Phi_{\rm J}\Big\}>0,
\]
It is positive because, by (e), a convex combination of $\Phi_{\rm J}$ and $\Phi_{\rm R}$ is positive.

\begin{proposition}[Characterization of the CPE-optimal contract]\label{prop:appA_char} We have:
\begin{enumerate}
\item if $z_3<0$, the optimal wage scheme is $RPE_1$ when $z_1<0$ and IPE when $z_1>0$;
\item if $z_3>0$ and $z_1<0$, the optimal wage scheme is $RPE_2$ when $z_4>0$ and $JPE_1$ when $z_4<0$;
\item if $z_3>0$ and $z_1>0$, the optimal wage scheme is $RPE_3$ when $z_2>0$ and $JPE_1$ when $z_2<0$.
\end{enumerate}
\end{proposition}

\begin{proof}

Recall from Lemma~\ref{lemma:appA_identities} that $\Phi_{HL}>0\iff z_1<0$, $\Phi_{\rm R}>\Phi_{\rm I}\iff z_3>0$, $\Phi_{\rm R}>\Phi_{\rm J}\iff z_2>0$ and $\Phi_{\rm R}+\Phi_{HL}>\Phi_{\rm J}\iff z_4>0$.

\emph{Case $z_3<0$.} Then $\Phi_{\rm I}>\Phi_{\rm R}$, and by Lemma~\ref{lemma:appA_identities}(a), $\Phi_{\rm I}+\Phi_{HL}-\Phi_{\rm J}=-z_3+Aq_1\Delta q>0$. If $\Phi_{HL}\le0$, this also gives $\Phi_{\rm I}\ge\Phi_{\rm I}+\Phi_{HL}>\Phi_{\rm J}$. Hence $V^*=\Phi_{\rm I}+\Phi_{HL}^+$, which is attained by $RPE_1$ if $z_1<0$ and by IPE if $z_1>0$.

\emph{Case $z_3>0$.} Then $\Phi_{\rm R}>\Phi_{\rm I}$ and $V^*=\max\{\Phi_{\rm R}+\Phi_{HL}^+,\Phi_{\rm J}\}$. If $z_1<0$, the comparison is between $\Phi_{\rm R}+\Phi_{HL}$ ($RPE_2$) and $\Phi_{\rm J}$, whose sign is that of $z_4$. If $z_1>0$, the comparison is between $\Phi_{\rm R}$ ($RPE_3$) and $\Phi_{\rm J}$, whose sign is that of $z_2$.
\end{proof}

\subsubsection{Proofs of Proposition \ref{proposition:0_1}, \ref{proposition:2_inf} and \ref{proposition:1_2} }

\begin{proof}[Proof of Proposition \ref{proposition:0_1}]
Let $A<1$. Then $z_1=-1+A(1-(1-q_1)\sigma)\le A-1<0$ and $z_4=1-A(1-q_1\sigma)\ge1-A>0$. By Proposition~\ref{prop:appA_char}, the optimal contract is $RPE_1$ if $z_3<0$ and $RPE_2$ if $z_3>0$. If $A<0.8$, then since $1+q_1(1-q_1)-q_0(1+q_1)\le\frac54$, we have $z_3\le-1+\frac54A<0$, so $RPE_1$ is optimal. 
\end{proof}

\begin{proof}[Proof of Proposition \ref{proposition:2_inf}]
Let $A>2$. Since $q_0<q_1$, we have $(1-q_1)\sigma<2q_1(1-q_1)\le\frac12$ and $z_1=-1+A(1-(1-q_1)\sigma)>-1+\frac A2>0$, so $\Phi_{HL}<0$. Thus $2\max_{v\in T}c(v)=\max\{\Phi_{\rm I},\Phi_{\rm R},\Phi_{\rm J}\}$, so at least one of IPE, $RPE_3$, and $JPE_1$ is optimal. 

Now I derive Table~\ref{optimal_3}. Since $z_1>0$, Proposition~\ref{prop:appA_char} gives IPE if $z_3<0$, $RPE_3$ if $z_3>0$ and $z_2>0$, and $JPE_1$ if $z_3>0$ and $z_2<0$. It therefore suffices to show that $z_2<0$ implies $z_3>0$. Suppose $z_2=(1-2q_1)\big((1-\sigma)A-1\big)<0$. If $q_1<\frac12$, then $\sigma<1$ and $(1-q_1)(2-\sigma)>\frac12$. If $q_1>\frac12$, then $(1-\sigma)A>1$. In both cases $A\big((1-\sigma)+(1-q_1)(2-\sigma)\big)>1$, so $\Phi_{\rm J}>\Phi_{\rm I}$ by Lemma~\ref{lemma:appA_identities}(f). If $z_3\le0$, then (a) together with $\Phi_{HL}<0$ would give $\Phi_{\rm I}>\Phi_{\rm I}+\Phi_{HL}>\Phi_{\rm J}$, a contradiction. Hence $z_3>0$. 

In the main text I discuss the intuition and the parameters $(q_1,q_0)$ under which IPE, $JPE_1$, and $RPE_3$ are optimal respectively.  
\end{proof}

\begin{proof}[Proof of Proposition \ref{proposition:1_2}] I derive Table~\ref{optimal_2} here. Proposition~\ref{prop:appA_char} gives IPE if $z_3<0<z_1$, $RPE_1$ if $z_3<0$ and $z_1<0$, and $RPE_2$ if $z_1<0<z_3$ and $z_4>0$. For the remaining two rows, Lemma~\ref{lemma:appA_identities} gives the following implications. If $z_1<0$ and $z_4<0$, then $\Phi_{\rm J}>\Phi_{\rm R}+\Phi_{HL}>\Phi_{\rm R}$, so $z_2<0$. If $z_1>0$ and $z_2<0$, then $\Phi_{\rm J}>\Phi_{\rm R}>\Phi_{\rm R}+\Phi_{HL}$, so $z_4<0$. Hence, given $z_3>0$, $JPE_1$ is optimal if and only if $z_2<0$ and $z_4<0$. Similarly, if $z_1>0$ and $z_4>0$, then $z_2>0$; and if $z_2>0$ and $z_4<0$, then $\Phi_{\rm R}+\Phi_{HL}<\Phi_{\rm J}<\Phi_{\rm R}$, so $z_1>0$. Hence, given $z_3>0$, $RPE_3$ is optimal if and only if $(z_1>0,z_4>0)$ or $(z_2>0,z_4<0)$.

To complete the proof of Proposition~\ref{proposition:1_2}, I show each parameter space is non-empty by constructing $(q_1,q_0)$ strictly satisfying the requirements. 

 Fix $A\in(1,2)$ and let $a=1-1/A\in(0,\frac12)$. Write $q_0=q_1-\varepsilon$ with $\varepsilon\ge0$. Notice $z_i$ is continuous at $\varepsilon =0$.  At $\varepsilon=0$, we have
\[
z_1<0\iff 2q_1(1-q_1)>a,\qquad z_3<0\iff 2q_1^2>a,\qquad z_4<0\iff 2q_1^2<a,
\]
and, for $q_1<\frac12$, $z_2<0\iff 2q_1>a$. 

For IPE, let $q_1=1-\frac a4$. Then $2q_1(1-q_1)=\frac a2-\frac{a^2}{8}<a$ and $2q_1^2>\frac12>a$, so $z_1>0$ and $z_3<0$ at $\varepsilon=0$, and hence also at $(q_1,q_1-\varepsilon)$ for small $\varepsilon>0$. In words, there exists an open set of $(q_1,q_0)$ under which IPE is strictly better than all other possible wage schemes. Similar constructions hold for the following cases:
\begin{itemize}
\item \emph{$RPE_1$}: $q_0=q_1=\frac12$. Then $2q_1(1-q_1)>a$, so $z_1<0$ and $z_3<0$.
\item \emph{$JPE_1$}: $q_0=q_1\in\big(\frac a2,\sqrt{a/2}\big)\subset(0,\frac12)$. Then $2q_1>a$ and $2q_1^2<a$, so $z_2<0$, $z_3>0$ and $z_4<0$.
\item \emph{$RPE_3$}: $q_1=\frac{A-1}{2A}$, $q_0=0$. Then $1-2q_1=\frac1A>0$ and $(1-q_1)A-1=\frac{A-1}{2}>0$, so $z_2>0$; $z_3=-1+A(1+q_1(1-q_1))>A-1>0$; and $z_4=1-A+Aq_1^2=(A-1)\big(\frac{A-1}{4A}-1\big)<0$.
\item \emph{$RPE_2$}: $q_1=\frac12$ and $\sigma\in\big(\max\{\frac12,2-\frac2A\},\frac{4-2/A}{3}\big)$, an interval that is non-empty since $A<2$, with $q_0=\sigma-\frac12$. Then $z_1=-1+A(1-\frac\sigma2)<0$ and $z_4=1-A(1-\frac\sigma2)>0$ because $\sigma>2-\frac2A$, and $z_3=-1+A(2-\frac32\sigma)>0$ because $\sigma<\frac{4-2/A}{3}$.
\end{itemize}
\end{proof}

\subsection{Proof of Lemma \ref{lemma:fixed_reference_point} and Proposition \ref{prop:fixed-net-zero}}
Denote $$V_s(M) = \max_{w\in \mathcal F(M)}\mathbb E_{W_1\sim G_1(1,1)}[u(W_1,1)] - \mathbb E_{W_1\sim G_1(0,1)}[u(W_1,0)]$$
Write $x=w_{LH}$ for the low performer's wage when the other agent succeeds and $y=w_{LL}$ for the wage each agent receives when both evaluations are low. For each pool $M$, define
\begin{align*}
x^*(M)=\underset{0\le x\le M/2}{\arg\max}\;\Big\{&
 (1-q_1)\big[q_1u(M-x,1)-q_0u(M-x,0)\big]\\
 &+q_1\big[(1-q_1)u(x,1)-(1-q_0)u(x,0)\big]\Big\},\\[3pt]
y^*(M)=\underset{0\le y\le M/2}{\arg\max}\;\Big\{&
 (1-q_1)u(y,1)-(1-q_0)u(y,0)\Big\}.
\end{align*}

\begin{lemma}
    For every fixed target $s\in\mathbb R$, the equation $V_s(M)=0$ has a unique solution $M^*>0$. This solution is the object of the principal's problem. 
\end{lemma}

\begin{proof}
Notice that \[
\begin{aligned}
V_s(M)=\max_{w\text{ feasible at }M}\;\Big\{&
    q_1\big[q_1u(w_{HH},1)-q_0u(w_{HH},0)\big] \\
&+ (1-q_1)\big[q_1u(w_{HL},1)-q_0u(w_{HL},0)\big] \\
&+ q_1\big[(1-q_1)u(w_{LH},1)-(1-q_0)u(w_{LH},0)\big] \\
&+ (1-q_1)\big[(1-q_1)u(w_{LL},1)-(1-q_0)u(w_{LL},0)\big]
\Big\}.
\end{aligned}
\]
For each wage realization $w$, $q_1u(w,1)-q_0u(w,0)$ is strictly increasing in $w$. To see this, for $a\in \{0,1\}$, let
 \[
\Delta_a
:=u(w+\varepsilon,a)-u(w,a)
=\varepsilon+\mu(w-ad-s+\varepsilon)-\mu(w-ad-s).
\]

Since $w-d-s<w-s$, concavity of $\mu$ implies
\[
\mu(w-d-s+\varepsilon)-\mu(w-d-s)
\ge \mu(w-s+\varepsilon)-\mu(w-s).
\]
Hence $\Delta_1\ge\Delta_0$. Since $\mu$ is nondecreasing,
$\Delta_0\ge\varepsilon>0$. Raising $w$ by $\varepsilon$ therefore
increases $q_1u(w,1)-q_0u(w,0)$ by
\[
q_1\Delta_1-q_0\Delta_0
=\Delta q\,\Delta_0+q_1(\Delta_1-\Delta_0)>0.
\]

The first two terms in the objective are thus strictly increasing
in $w_{HH}$ and $w_{HL}$, respectively. Hence every maximizer satisfies
\[
w_{HH}=M/2,\qquad w_{HL}=M-w_{LH}.
\]

Writing $x=w_{LH}$ and $y=w_{LL}$, the remaining constraints reduce
to $0\le x,y\le M/2$. Indeed, $w_{LH}\le w_{HH}$ gives $x\le M/2$,
and $2w_{LL}\le M$ gives $y\le M/2$, so $w_{HL}=M-x\ge y=w_{LL}$
holds automatically. The first term in the objective is now fixed,
the second and third depend only on $x$, and the fourth depends only
on $y$. Thus the two wages can be chosen independently from
$x^*(M)$ and $y^*(M)$, respectively.

Both objectives are continuous and attain their maxima on the compact interval $[0,M/2]$. Hence $x^*(M)$ and $y^*(M)$ are nonempty. Clearly $V_s(M)$ is continuous and strictly increasing in $M$.  $V_s(0)=u(0,1)-u(0,0)<0$, and $\lim_{M\to \infty} V_s(M) =\infty$ because $q_1u(w,1)-q_0u(w,0)$ eventually has slope $(1+\eta)\Delta q>0$.  Hence $V_s(M)$ crosses zero exactly once. IC requires $V_s(M)\ge0$ so this root is the minimum pool.
\end{proof}

Now I prove Lemma \ref{lemma:fixed_reference_point}. 
\begin{proof}
By previous lemma,  the principal's problem is solved by the unique $M^*$ such that $V_s(M^*)=0$. We now show $x^*(M^*)\le y^*(M^*)$. 

Suppose otherwise $\exists x\in x^*(M), y\in y^*(M), x>y$. By definition, 
\[(1-q_1)\big[q_1u(M-x,1)-q_0u(M-x,0)\big]
 +q_1\big[(1-q_1)u(x,1)-(1-q_0)u(x,0)\big]\]
 is weakly larger than 
\[(1-q_1)\big[q_1u(M-y,1)-q_0u(M-y,0)\big]
 +q_1\big[(1-q_1)u(y,1)-(1-q_0)u(y,0)\big]\]
 We have shown before that the monotonicity and concavity of $\mu$ implies that $q_1u(w,1)-q_0u(w,0)$ is strictly increasing in $w$, so $x>y$ would imply that the first term is strictly larger under $y$. But $y\in y^*(M)$ shows the second term is weakly larger under $y$, which violates the definition of $x^*(M)$. So we must have $w_{LH}\le w_{LL}$.

Finally, if $x=M^*/2$, then $x\le y\le M^*/2$ implies that all four wages equal $M^*/2$, and a constant wage is never feasible. 
\end{proof}

Now I prove Proposition \ref{prop:fixed-net-zero}.

\begin{proof}
When $s=0$, shirking yields $u(w,0)=(1+\eta)w$ at every nonnegative wage. Working yields
\[
u(w,1)=(1+\eta)(w-d)-\eta(\lambda-1)\max\{d-w,0\}.
\]
The last term is nonpositive.
Notice that 
\[
\begin{aligned}
&\mathbb E_{G_1(1,1)}[u(W_1,1)]-\mathbb E_{G_1(0,1)}[u(W_1,0)]\\
&=(1+\eta)\Big\{\Delta q
 \big[q_1(w_{HH}-w_{LH})+(1-q_1)(w_{HL}-w_{LL})\big]-d\Big\}\\
&\quad-\eta(\lambda-1)\,\mathbb E_{G_1(1,1)}\big[\max\{d-W_1,0\}\big]
\\
&\le (1+\eta)\Big\{\Delta q
 \big[q_1(w_{HH}-w_{LH})+(1-q_1)(w_{HL}-w_{LL})\big]-d\Big\}
 \\
 &\le (1+\eta)\Big\{\Delta q
 \big[q_1M/2+(1-q_1)M\big]-d\Big\}
 \\
 & = (1+\eta)\big[\Delta q\,M(1-q_1/2)-d\big]
\end{aligned}
\]
So if $M\le 2d$, then \[
\Delta q\,M(1-q_1/2)\le d\,q_1(2-q_1)<d.
\]
Thus no such pool implements effort, and $M^*>2d$.

Fix $M=M^*$. By Lemma~\ref{lemma:fixed_reference_point}, both  $w_{H,H}$ and $w_{H,L}$ are at least $M/2>d$. When $w>d$, we have \[
u(w,1)=(1+\eta)(w-d),\qquad u(w,0)=(1+\eta)w.
\]
so
\[
\begin{aligned}
(1-q_1)u(w,1)-(1-q_0)u(w,0)
&=(1+\eta)\big[(1-q_1)(w-d)-(1-q_0)w\big]\\
&=-(1+\eta)\Delta q\,w-(1+\eta)(1-q_1)d.
\end{aligned}
\]

which is strictly decreasing on $[d,\infty)$. Recall that 
\[
y^*(M)=\arg\max_{0\le y\le M/2}
\big\{(1-q_1)u(y,1)-(1-q_0)u(y,0)\big\}.
\]
which can be then written as 
\[
y^*(M)=\arg\max_{0\le y\le d}
\big\{(1-q_1)u(y,1)-(1-q_0)u(y,0)\big\}.
\]
On this interval, $u(w,1)=(1+\eta\lambda)(w-d)$ and $u(w,0)=(1+\eta)w$. The slope of the objective for $y$ is therefore
\[
(1-q_1)(1+\eta\lambda)-(1-q_0)(1+\eta)
=(1-q_1)\big[\eta(\lambda-1)-\Omega_1\big].
\]
so $y^* = 0$ if $\eta(\lambda-1) < \Omega_1$ and $y^* = d$ if $\eta(\lambda-1) > \Omega_1$. 

Similarly, recall that
\[
\begin{aligned}
x^*(M)=\arg\max_{0\le x\le M/2}\;\Big\{&
(1-q_1)\big[q_1u(M-x,1)-q_0u(M-x,0)\big]\\
&+q_1\big[(1-q_1)u(x,1)-(1-q_0)u(x,0)\big]\Big\}.
\end{aligned}
\]
For every feasible $x$, the winner's wage satisfies $M-x\ge M/2>d$.
Hence
\[
q_1u(M-x,1)-q_0u(M-x,0)
=(1+\eta)\big[\Delta q(M-x)-q_1d\big],
\]
which is strictly decreasing in $x$. On $[d,M/2]$, the second term
in the objective is also strictly decreasing in $x$, as shown above
for $y$. Thus the maximization can be restricted to $0\le x\le d$.

On this interval, $u(x,1)=(1+\eta\lambda)(x-d)$ and
$u(x,0)=(1+\eta)x$, while $M-x>d$. The slope of the objective for
$x$ is therefore
\[
\begin{aligned}
&-(1-q_1)(1+\eta)\Delta q
 +q_1\big[(1-q_1)(1+\eta\lambda)-(1-q_0)(1+\eta)\big]\\
&\qquad=q_1(1-q_1)\eta(\lambda-1)-(1+\eta)\Delta q\\
&\qquad=q_1(1-q_1)\big[\eta(\lambda-1)-\Omega_2\big].
\end{aligned}
\]
Thus the unique maximizer is $x^*=0$ if $\eta(\lambda-1)<\Omega_2$
and $x^*=d$ if $\eta(\lambda-1)>\Omega_2$. Finally, $\Omega_2=\Omega_1/q_1>\Omega_1$. 
\end{proof}

\subsection{Proofs of Propositions~\ref{prop:rewrite-pe} and~\ref{prop:rewrite-ppe}}

PE problem can be written as
\[
\min_{M>0,\;v\in T} M
\qquad\text{s.t.}\qquad
M\Delta q\,e_1(v)\ge d
\]

For fixed $v$ with $e_1(v)>0$, the least feasible pool is $d/[\Delta q\,e_1(v)]$. Hence
\[
 M_{\mathrm{PE}}=\frac{d}{\Delta q\,\max_{v\in T}e_1(v)}
                =\frac{d}{\Delta q\,\max_{v\in V(T)}e_1(v)}.
\]
After normalizing the minimum wage to zero, $e_1$ is linear on each fixed wage ordering and attains its maximum at a vertex there. Hence there exists $v\in V(T)$ and some $M>0$ such that the PE solution is equal to $vM$. I use this restriction to solve PE problem. 

For the PPE problem, because of the ``either-or'' structure, the goal function can be written as $M^*=\min\{M_1,M_2\}$, where $M_1,M_2$ are goal functions for two problems respectively.

\emph{Excluding shirking.} 
Notice that \eqref{eq:rewrite-exclude} implies \eqref{eq:rewrite-pe}, because 
\[[U_1(1;1,1)-U_1(0;1,1)] - [U_1(1;0,1)-U_1(0;0,1)] \]
is equal to
\[
\eta(\lambda-1)\left[d+M(\Delta q)^2\int_0^1 z(u)^2\,du\right]\ge0.
\]
So
\[
 M_1=\inf\bigl\{M>0:\ \exists v\in T,\ M\Delta q\,e_0(v)>d\bigr\}
     =\frac{d}{\Delta q\, \max_{v\in V(T)}e_0(v)}.
\]

The strict inequality makes $M_1$ an unattained infimum.

\emph{Preferring work.} The second branch requires both \eqref{eq:rewrite-pe} and \eqref{eq:rewrite-prefer}. For a fixed shape $v$, the least pool satisfying both weak inequalities is
\[
 M_2(v)=
 \begin{cases}
 \displaystyle\frac{d}{\Delta q\,\min\{e_1(v),c(v)\}},
    & \min\{e_1(v),c(v)\}>0,\\[4pt]
 +\infty, & \min\{e_1(v),c(v)\}\le0 .
 \end{cases}
\]
Thus $M_2=\min_{v\in T}M_2(v)$. PPE problem is
\[
M_{\mathrm{PPE}}
=\min\left\{
\frac{d}{\Delta q\,\displaystyle\max_{v\in V(T)}e_0(v)},
\quad
\frac{d}{\Delta q\,\displaystyle\max_{v\in T}\min\{e_1(v),c(v)\}}
\right\}
\]

\paragraph{Proof of Proposition~\ref{prop:rewrite-pe}.}
\begin{proof}
I have shown
\[
 M_{\mathrm{PE}}
                =\frac{d}{\Delta q\,\max_{v\in V(T)}e_1(v)}.
\]
I now maximize $e_1(v)$. Recall
\[e_1(v)=\int_0^1 z(u)+z(u)\frac{\eta(\lambda-1)}{1+\eta}S_1(u)du\]

Its first integral is
\[
\int_0^1 z(u)\,du
=q_1(v_{HH}-v_{LH})+(1-q_1)(v_{HL}-v_{LL})\le (2-q_1)/2.
\]
Equality requires $v^*=(1/2,1,0,0)$. I now show $v^*$ also maximizes the second integral.  It suffices to compare grid candidates in $V(T)$.

Recall $S_1(u)=P_1\big(\Theta(v,u)\big)$ and $z(u)=\big[P_1\big(\Theta(v,u)\big)-P_0\big(\Theta(v,u)\big)\big]/\Delta q$.
For $v^*$, the wage exceeds $u$ in states $HH,HL$ for $0\le u<1/2$, and only in state $HL$ for $1/2\le u<1$. Thus $z(u)S_1(u)=q_1,\forall 0\le u<1/2$ and $z(u)S_1(u)=q_1(1-q_1)^2, \forall 1/2\le u<1$. 

If $v_{LH}=0$, then $zS_1\le q_1$ on the lower interval. Indeed, if $LL\notin\Theta(v,u)$, then $\Theta(v,u)\subseteq\{HH,HL\}$, so $S_1\le q_1$ and $z\le1$. If $LL\in\Theta(v,u)$, monotonicity gives $HL\in\Theta(v,u)$, so $\Theta(v,u)\in\{\{HL,LL\},\{HH,HL,LL\}\}$, $z\le q_1$ and $S_1\le1$. On the upper interval only $HL$ can exceed the threshold, giving $zS_1\le q_1(1-q_1)^2$. Thus $v^*$ dominates all $v\in V(T)$ with $v_{LH}=0$. 

If $v_{LH}>0$, the grid and the wage constraints imply $v_{LH}=v_{HH}=1/2$ and $v_{HL}\le1/2$. The upper interval contributes zero. On the lower interval, $HH,LH\in\Theta(v,u)$, so $z=0$ unless $HL\in\Theta(v,u)$ and $LL\notin\Theta(v,u)$. In that case $\Theta(v,u)=\{HH,HL,LH\}$, $z=1-q_1$ and $S_1=q_1+(1-q_1)q_1$. Hence
\[
 2\int_0^1 z(u)S_1(u)\,du
 \le q_1(1-q_1)(2-q_1)
 =q_1+q_1(1-q_1)^2-q_1^2
 <q_1+q_1(1-q_1)^2 .
\]which completes the proof.
\end{proof}

\paragraph{Proof of Proposition~\ref{prop:rewrite-ppe}.}
\begin{proof}
Using the reduction to $M_1$ and $M_2$ above, and $e_0(1/2,1,0,0)>0$, we obtain
\[
 M_{\mathrm{PPE}}=\min\{M_1,M_2\}
 =\frac{d}{\Delta q\,\max\!\left\{
       \max_{v\in V(T)}e_0(v),\
       \max_{v\in T}\min\{e_1(v),c(v)\}\right\}}.
\]
In particular,
\begin{align*}
 M_1<M_2
 &\iff \max_{v\in V(T)}e_0(v)>\max_{v\in T}\min\{e_1(v),c(v)\}
\end{align*}

The first maximum is already over $V(T)$. For the second, fix a weak wage ordering with minimum wage zero. Both $e_1$ and $c$ are linear there. On the part where $e_1\le c$ the objective equals $e_1$, and on the part where $c\le e_1$ it equals $c$. Each part therefore has a maximizing vertex. Such a vertex is either an original vertex in $V(T)$ or the edge $e_1=c$. Thus it suffices to check $V(T)$ and the crossings of $e_1=c$ on segments between its elements with a common weak ordering.

I skip the characterization of the optimal contract, because it repeats the exercise used to derive the optimal contract under CPE. I provide some optimal wage schemes of forms IPE, RPE and JPE to show that they are all optimal wage scheme for some parameter space. Moreover, it's possible that the optimal contract fails to be any of them.

\emph{RPE.} I claim $v = (1/2,1,0,0)$ is PPE-optimal throughout the open region
\[
  2(1-q_1)<q_0<q_1<1,\qquad 0<\eta(\lambda-1)<1-q_1 .
\]
This region is nonempty for every $2/3<q_1<1$. Proposition~\ref{prop:rewrite-pe} already shows it's the unique maximizer of $e_1$. I now show it's also maximizer of $c$. Notice that
\begin{align*}
&2c(1/2,1,0,0)-(2-q_1)\\
&\quad=\eta(\lambda-1)
 \bigl[q_1+q_0-1+(1-q_1)\bigl((q_1+q_0)(1-q_1)-1\bigr)\bigr]\\
&\quad\ge \eta(\lambda-1)(2q_1+q_0-2)>0 .
\end{align*}

It suffices to show $(1/2,1,0,0)\in \arg\max_{v\in V(T)} c(v)$. At any other $v\in V(T)$, we have either $v_{HH}-v_{LH}=0$ or $v_{HL}-v_{LL}\le\tfrac12$. Since $q_1>1/2$, 
\[
\int_0^1 z(u)\,du
=q_1(v_{HH}-v_{LH})+(1-q_1)(v_{HL}-v_{LL}) \le \frac{2-q_1}{2}-\frac{1-q_1}{2}=\frac12 
\] 
By wage monotonicity $z\ge0$, and $S_1+S_0-1\le1$. Hence at each such vertex
\[
 c(v)\le [1+\eta(\lambda-1)]\int_0^1 z(u)\,du
 <\frac{2-q_1}{2}<c(1/2,1,0,0).
\]
Finally, 
\[
 \max_{v\in V(T)}e_0(v)
 \le\frac{2-q_1}{2}
 \le\min\{e_1(1/2,1,0,0),c(1/2,1,0,0)\}.
\]

\emph{IPE.} The shape $v=(1/2,1/2,0,0)$ is PPE-optimal whenever
\[
 (q_1,q_0)=(3/4,1/2),\qquad 0<\eta\le1,\qquad
 \tfrac32\le\eta(\lambda-1)\le\tfrac52 .
\]

\emph{JPE.} The shape $v=(1/2,1/2,1/2,0)$ is PPE-optimal whenever
\[
 (q_1,q_0)=(2/5,1/4),\qquad 0<\eta\le1,\qquad
 \tfrac{13}{5}\le\eta(\lambda-1)\le\tfrac{14}{5}.
\]

For $(q_1,q_0,\eta,\lambda)=(2/5,1/5,5,3)$, checking the candidates above gives
\[
 \max_{v\in T}\min\{e_1(v),c(v)\}=\frac{273}{425}>\frac{77}{200}=\max_{v\in V(T)}e_0(v),
\]
with the first maximum attained at $v=(1/2,44/85,41/85,0)$. This PPE-optimal contract falls outside all three categories because the other agent's high signal lowers pay when the agent's own signal is high and raises it when his own signal is low.

\end{proof}

\subsubsection{Proof of Proposition \ref{prop:random_independent}}

Because $U(F\mid H)$ is linear in each of $F$ and $H$ and $U(\delta_1)=1$, for any $q\in[0,1]$
\[
U\big(q\delta_1+(1-q)G\big)=q^2+(1-q)^2\,U(G)+q(1-q)\big[U(\delta_1\mid G)+U(G\mid\delta_1)\big].
\]
Therefore
\begin{equation}
\Pi(G)=\beta_{HH}+\beta_{LL}\,U(G)+\beta_{HL}\big[U(\delta_1\mid G)+U(G\mid\delta_1)\big],
\label{eq:random_Pi}
\end{equation}
where $\beta_{HH}=\frac{q_1^2-q_0^2}{\D q}=q_1+q_0$, $\beta_{LL}=\frac{(1-q_1)^2-(1-q_0)^2}{\D q}=-(2-q_1-q_0)$ and $\beta_{HL}=\frac{q_1(1-q_1)-q_0(1-q_0)}{\D q}=1-q_1-q_0$. Note $\beta_{HH}+\beta_{HL}=1$.

\begin{lemma}\label{lemma:random_U}
For any distribution $G$ on $[0,1]$,
\begin{align*}
U(G\mid\delta_1)+U(\delta_1\mid G)&=1-\eta(\lambda-1)+\big(1+\eta(\lambda-1)\big)\,\E_G[w],\\
U(G)&=\E_G[w]-\eta(\lambda-1)\int_0^1 G(w)\big(1-G(w)\big)\,dw,
\end{align*}
and
\begin{equation}
\Pi(G)=1-\eta(\lambda-1)\beta_{HL}+\int_0^1 \phi\big(G(w)\big)\,dw,
\label{eq:random_pointwise}
\end{equation}
where $\phi(x)=P\,(1-x)+Q\,x(1-x)$ with $P=\beta_{LL}+(1+\eta(\lambda-1))\beta_{HL}=\eta(\lambda-1)(1-q_1-q_0)-1$ and $Q=-\eta(\lambda-1)\beta_{LL}=\eta(\lambda-1)(2-q_1-q_0)\ge 0$.
\end{lemma}
\begin{proof}
Since every wage in the support of $G$ is at most $1$, $U(G\mid\delta_1)=\E_G[w+\eta\lambda(w-1)]$ and $U(\delta_1\mid G)=\E_G[1+\eta(1-w)]$; adding them gives the first identity. For the second, $\mu(x)+\mu(-x)=-\eta(\lambda-1)|x|$ and $W,R$ are i.i.d., so $\E[\mu(W-R)]=-\frac{\eta(\lambda-1)}{2}\E|W-R|$. Finally, $\E|W-R|=\int_0^1 \Pr(\min\{W,R\}\le t<\max\{W,R\})\,dt=2\int_0^1 G(t)(1-G(t))\,dt$. Substituting the first two identities into \eqref{eq:random_Pi} and using $\E_G[w]=\int_0^1(1-G(w))\,dw$ gives \eqref{eq:random_pointwise}.
\end{proof}

I now prove Proposition \ref{prop:random_independent}.
\begin{proof}
If $\eta(\lambda-1)=0$, then $P=-1$, $Q=0$ and $\kappa=-1<0$. \eqref{eq:random_pointwise} reads $\Pi(G)=1-\E_G[w]$, which is uniquely maximized by $G=\delta_0$. From now on let $\eta(\lambda-1)>0$, so that $Q>0$. The proof takes the ``guess and verify'' form and has three steps.

\emph{Step 1: the optimal $G$ has no density part.} Suppose $G$ has a smooth density $g$ and let $\Gamma(r)=\int_0^r G(w)\,dw$, so that $\Gamma'=G$ and $\Gamma''=g$. Integrating by parts, $\int_0^1 G(1-G)\,dw=\int_0^1\Gamma(r)g(r)\,dr$, and $\E_G[w]=\int_0^1 r g(r)\,dr$. Hence, by Lemma~\ref{lemma:random_U} and \eqref{eq:random_Pi},
\[
\Pi(G)=1-\eta(\lambda-1)\beta_{HL}+\int_0^1 \mathcal L\big(r,\Gamma(r),\Gamma''(r)\big)\,dr,\qquad \mathcal L(r,\Gamma,\Gamma'')=\big(P\,r+Q\,\Gamma\big)\,\Gamma''.
\]
Adjoin the constraint $\int_0^1 g\,dr=1$ with a multiplier $\nu$, i.e.\ replace $\mathcal L$ by $\mathcal L-\nu\Gamma''$. On any interval where $g>0$, the constraint $g\ge 0$ does not bind, so an optimal $G$ must satisfy the Euler--Poisson equation
\[
\mathcal L_{\Gamma}-\frac{d}{dr}\mathcal L_{\Gamma'}+\frac{d^2}{dr^2}\mathcal L_{\Gamma''}=0 .
\]
Here $\mathcal L_{\Gamma}=Q\,g$, $\mathcal L_{\Gamma'}=0$ and $\mathcal L_{\Gamma''}=P\,r+Q\,\Gamma-\nu$, so $\frac{d^2}{dr^2}\mathcal L_{\Gamma''}=Q\,g$, and the equation becomes $2Q\,g(r)=0$. Since $Q>0$, this contradicts $g>0$. Hence an optimal $G$ cannot have $g>0$ on any interval.

\emph{Step 2: atoms in $(0,1)$ can be removed.} Let $G=\sum_{k=1}^{n} p_k\delta_{a_k}$, with $0\le a_1<\dots<a_n\le 1$, and let $c_k=p_1+\dots+p_k$, $c_0=0$, $a_0=0$, $a_{n+1}=1$. Then $G=c_k$ on $[a_k,a_{k+1})$, so by \eqref{eq:random_pointwise}
\[
\Pi(G)=1-\eta(\lambda-1)\beta_{HL}+\sum_{k=0}^{n}\phi(c_k)\,(a_{k+1}-a_k).
\]
Holding the probabilities fixed, $\Pi$ is linear in each location $a_k$ on $[a_{k-1},a_{k+1}]$, with slope $\phi(c_{k-1})-\phi(c_k)$. Moving $a_k$ to $a_{k-1}$ or to $a_{k+1}$, whichever is better, weakly increases $\Pi$ and merges two atoms. Repeating this finitely many times shows that $G$ is weakly dominated by a distribution supported on $\{0,1\}$.

This extends to every distribution $G$ on $[0,1]$. Since $|\phi'(x)|=|Q(1-2x)-P|\le |P|+Q$ on $[0,1]$, \eqref{eq:random_pointwise} implies
\[
|\Pi(G)-\Pi(G')|\le (|P|+Q)\int_0^1|G(w)-G'(w)|\,dw
\]
for any two distributions $G,G'$ on $[0,1]$. Given $G$, define $G_n(w)=G(k/n)$ for $w\in[k/n,(k+1)/n)$, $k=0,\dots,n-1$, and $G_n(1)=1$. Then $G_n$ is the distribution function of a lottery with finitely many atoms (at $k/n$, $k=0,\dots,n$), and, since $0\le G(w)-G_n(w)\le G\big(\tfrac{k+1}{n}\big)-G\big(\tfrac kn\big)$ on $[k/n,(k+1)/n)$,
\[
\int_0^1|G(w)-G_n(w)|\,dw\le\frac1n\sum_{k=0}^{n-1}\Big[G\big(\tfrac{k+1}{n}\big)-G\big(\tfrac kn\big)\Big]\le\frac1n .
\]
Hence $\Pi(G)=\lim_{n\to\infty}\Pi(G_n)$, and each $\Pi(G_n)$ is bounded above by the value of some distribution supported on $\{0,1\}$. Therefore $\sup_G\Pi(G)$ over all distributions on $[0,1]$ equals the supremum over binary distributions on $\{0,1\}$.

\emph{Step 3: the optimal binary lottery.} Let $G=p\delta_0+(1-p)\delta_1$. Then $G=p$ on $[0,1)$ and
\[
\Pi(G)=1-\eta(\lambda-1)\beta_{HL}+\phi(p)=1-\eta(\lambda-1)\beta_{HL}+P(1-p)+Q\,p(1-p),
\]
which is strictly concave in $p$ with unconstrained maximizer $x^*=\frac{Q-P}{2Q}$. Since $P+Q=\kappa$ and $Q-P=1+\eta(\lambda-1)>0$, we have $x^*>0$, and $x^*<1$ if and only if $\kappa>0$. Hence, if $\kappa\le 0$, $\phi$ is increasing on $[0,1]$ and the optimal $p$ is $1$, i.e.\ $G=\delta_0$; if $\kappa>0$, the optimal $p$ is $p^*=x^*$, and $1-p^*=\frac{P+Q}{2Q}=\frac{\kappa}{2\eta(\lambda-1)(2-q_1-q_0)}$.

Finally, the optimal value of the goal function is $\Pi=1-\eta(\lambda-1)(1-q_1-q_0)$ if $\kappa\le0$, and, if $\kappa>0$,
\[
\Pi=1-\eta(\lambda-1)\beta_{HL}+\frac{(P+Q)^2}{4Q}
=1-\eta(\lambda-1)(1-q_1-q_0)+\frac{\kappa^2}{4\eta(\lambda-1)(2-q_1-q_0)}
\]
which is
\[\frac{(1+\eta(\lambda-1))^2}{4\eta(\lambda-1)(2-q_1-q_0)}\]
\end{proof}

\subsection{Proof of Proposition \ref{prop:simulate}}

\begin{proof}
Normalize the bonus to one. If the agent receives zero with probability $p$ after a low evaluation, his wage under effort $a$ equals one with probability $s_a=1-(1-q_a)p$ and zero otherwise. By Lemma~\ref{lemma:random_U}, $U(F_a)=s_a-\eta(\lambda-1)s_a(1-s_a)$. Since $s_1-s_0=\D q\,p$ and $s_1(1-s_1)-s_0(1-s_0)=-\D q\,p+\D q\,(2-q_1-q_0)p^2$,
\[
\begin{aligned}
\Pi(p)=\frac{U(F_1)-U(F_0)}{\D q}&=\big(1+\eta(\lambda-1)\big)p-\eta(\lambda-1)(2-q_1-q_0)p^2\\
&=\Pi(\hat p)-\eta(\lambda-1)(2-q_1-q_0)(p-\hat p)^2,
\end{aligned}
\]
where $\hat p=\big(1+\eta(\lambda-1)\big)/\big[2\eta(\lambda-1)(2-q_1-q_0)\big]$. Hence $\Pi(p)>\Pi(p')$ if and only if $|p-\hat p|<|p'-\hat p|$. If $\hat p<1$, then $p^*=\hat p$. If $\hat p\ge1$, then $p^*=1$, and for $p,p'\in[0,1]$ both distances rank $p$ and $p'$ in the same way, since both decrease in $p$. The required pool is $M=2d/(\D q\,\Pi(p))$, which decreases in $\Pi(p)$. Finally, when $\eta(\lambda-1)>2$, Proposition~\ref{proposition:2_inf} implies that at least one of these three contracts is optimal.
\end{proof}

\section{Extension: Participation Constraint}
\label{appendix_PC}
I add a participation constraint with zero reservation utility to \eqref{equation:Goal_Program}.
I retain Assumptions~\ref{assumption:monotone} and~\ref{assumption:limited} and use $w=Mv$,
$v\in T$, and the notation of Appendix~\ref{appendix:layer}.
Fix $a_2=1$ and let $W_a,W'_a$ be independent draws from $G_1(a,1)$. Under CPE,
\begin{equation}\label{pc:utility}
 U_1(a;a,1)=V_a(w)-ad,\qquad
 V_a(w)=\E W_a-\frac A2\E|W_a-W'_a|.
\end{equation}
The incentive constraint \eqref{eq:cpeic} and the participation constraint are
\begin{equation*}\tag{IC}\label{pc:ic}
 V_1(w)-V_0(w)\ge d,
\end{equation*}
\begin{equation*}\tag{PC}\label{pc:pc}
 V_1(w)\ge d.
\end{equation*}
By Lemma~\ref{lem:rewrite-coeff}, $V_1(v)-V_0(v)=\Delta q\,c(v)$.
Since $V_a(Mv)=MV_a(v)$, the minimum pool with \eqref{pc:pc} satisfies
\begin{equation}\label{pc:opt}
 \frac d{M^*}
 =\max_{v\in T}\min\{V_1(v)-V_0(v),\,V_1(v)\}.
\end{equation}

\subsection{Preview of Results under Participation Constraint}

\begin{proposition}\label{pc:types}
\leavevmode
\begin{enumerate}
\item[(i)] For $0\le A\le1$, the optimal bonus scheme is unchanged from Proposition \ref{proposition:0_1}.
\item[(ii)] For every $A>1$ and each of IPE, JPE and RPE, there exists an evaluation technology $0<q_0<q_1<1$ for which the unique optimal wage scheme has that form and both \eqref{pc:ic} and \eqref{pc:pc} bind.
\end{enumerate}
\end{proposition}

\begin{proof}
(i) Since $W_0,W'_0\ge0$ and $0\le A\le1$, \eqref{pc:utility} gives
\[
 V_0(w)=(1-A)\E W_0+A\E\min\{W_0,W'_0\}\ge0
\]
Hence $V_1(w)\overset{\eqref{pc:ic}}{\ge}d+V_0(w)\ge d$, which implies \eqref{pc:pc}.

(ii) Fix $1<A<3,$ and let $\alpha=1-1/A$. It's sufficient to show that IPE (with $v=(1/2,1/2,0,0)$) is optimal for $(q_1,q_0)=(1-\alpha/2,\alpha)$, JPE (with $v=(1/2,1/2,1/2,0)$) is optimal for $(q_1,q_0)=(\alpha/(2-\alpha),\alpha/2)$, and RPE (with $v=(1/2,1/2,0,1/2)$) is optimal for $(q_1,q_0)=(1-\alpha/2,\alpha/(2-\alpha))$. To show optimality, it's sufficient to show it satisfies the optimality requirements stated in Proposition \ref{prop:appA_char} and satisfies \eqref{pc:pc}.

For IPE, $z_1/A=\alpha-(1-q_1)\sigma>0$ and $z_3/A=q_1(1-q_1-\alpha)<0$.
By Proposition~\ref{prop:appA_char}, IPE is uniquely optimal in \eqref{equation:Goal_Program}.
Let $w=M_{\rm CPE}v$. Since $q_0=\alpha=1-1/A$, \eqref{pc:utility} gives
\[
 V_0(w)=\frac{M_{\rm CPE}}{2}q_0[1-A(1-q_0)]=0.
\]
Since \eqref{pc:ic} binds by \eqref{eq:appA_M}, $V_1(w)=d+V_0(w)=d$.
Thus \eqref{pc:pc} also binds, and IPE remains uniquely optimal after imposing \eqref{pc:pc}.

For JPE with $v=(1/2,1/2,1/2,0)$, since $q_1<1/2$ and $\sigma-\alpha=q_1q_0$,
\[
 z_2/A=-(1-2q_1)q_1q_0<0,\qquad
 z_4/A=-q_1(1-q_1)-(1-2q_1)q_0<0.
\]
By Lemma~\ref{lemma:appA_identities}(a), $z_3=A\Delta q-z_4>0$. Thus $\Phi_{\rm J}>\Phi_{\rm R}+\max\{0,\Phi_{HL}\}$ and $\Phi_{\rm R}>\Phi_{\rm I}$.
Under JPE, the agent receives zero only in $LL$. Since $(1-q_1)(1-q_0)=1-\alpha=1/A$, \eqref{pc:utility} gives
\[
 V_0(v)=\tfrac12[1-(1-q_1)(1-q_0)][1-A(1-q_1)(1-q_0)]=0.
\]

For RPE with $v=(1/2,1/2,0,1/2)$, $q_1>\max\{\alpha,1/2\}$ and
\[
 z_1/A=\alpha(1-\sigma/2)>0,\quad z_2/A=(1-2q_1)(\alpha-\sigma)>0,\quad
 z_3/A=\frac{\alpha(4-6\alpha+\alpha^2)}{8q_1}>0.
\]
Under RPE, the agent receives zero only in $LH$. Since $q_1(1-q_0)=1-\alpha=1/A$, \eqref{pc:utility} gives
\[
 V_0(v)=\tfrac12[1-q_1(1-q_0)][1-Aq_1(1-q_0)]=0.
\]

For $A\ge 3$, the same argument shows that IPE is optimal for $(q_1,q_0)=((1+\alpha)/2,\alpha)$. By Proposition~\ref{pc:fixed}, JPE is optimal for $(q_1,q_0)=(3/5,1/6)$ and RPE is optimal for $(q_1,q_0)=(2/5,1/6)$, because $\bar A(q_1,q_0)=3$ at both points.
\end{proof}

One can follow the same procedure as in Appendix~\ref{appendix:layer} to get the full characterization of optimal wage scheme. The optimal wage scheme may take more forms since binding \eqref{pc:pc} may generate interior solutions. I now highlight the results.

For $A\geq 2$, the optimal wage scheme can take one of the following seven forms. Let $x=M/2$ and let $y\in(0,x)$ denote the payment that makes the participation constraint bind. Then the optimal wage scheme may be:

\begin{table}[htbp]
\centering
\begin{tabular}{|c|c|c|}
\hline
Evaluation & $(w_{HH},w_{HL},w_{LH},w_{LL})$ & PC \\
\hline
IPE & $(x,x,0,0)$ & May be slack \\
\hline
RPE & $(x,x,0,x)$ & May be slack \\
RPE & $(x,x,y,x)$ & Binding \\
RPE & $(x,x,0,y)$ & Binding \\
\hline
JPE & $(x,x,x,0)$ & May be slack \\
JPE & $(x,x,x,y)$ & Binding \\
JPE & $(x,x,y,0)$ & Binding \\
\hline
\end{tabular}
\caption{Potentially optimal wage schemes with a participation
constraint for $A\geq 2$.}
\label{table:PC_candidates}
\end{table}

For $1<A<2$, the optimal wage scheme may take one of the
following ten forms. Let $x=M/2$, and let $y\in(0,x)$ and
$u\in(x,2x)$ denote the payments that make the participation
constraint bind whenever they appear.

\begin{table}[htbp]
\centering
\begin{tabular}{|c|c|c|}
\hline
Evaluation & $(w_{HH},w_{HL},w_{LH},w_{LL})$ & PC \\
\hline
IPE & $(x,x,0,0)$ & May be slack \\
\hline
RPE & $(x,2x,0,0)$ & May be slack \\
RPE & $(x,2x,0,x)$ & May be slack \\
RPE & $(x,x,0,x)$ & May be slack \\
RPE & $(x,u,0,0)$ & Binding \\
RPE & $(x,2x,0,y)$ & Binding \\
RPE & $(x,x,y,x)$ & Binding \\
RPE & $(x,x,0,y)$ & Binding \\
\hline
JPE & $(x,x,x,0)$ & May be slack \\
JPE & $(x,x,x,y)$ & Binding \\
\hline
\end{tabular}
\caption{Potentially optimal wage schemes with a participation
constraint for $1<A<2$.}
\label{table:PC_candidates_moderate}
\end{table}

I conclude the discussion of participation constraints by presenting the additional result for the  characterization of the optimal wage scheme and showing how the methods of Lovasz extension can be applied.

\begin{proposition}\label{pc:fixed}
Fix $0\le q_0<q_1<1$ with $q_1\ne1/2$, and let $m=\min\{q_1,1-q_1\}$ and $\bar A(q_1,q_0)=1/[(1-q_0)m]$. For $A\ge\bar A(q_1,q_0)$,
\begin{itemize}
    \item The optimal wage scheme is RPE with $w=(x,x,y,x)$ when $q_1<1/2$ and JPE with $w=(x,x,x,y)$ when $q_1>1/2$.
    \item $x=M^*/2$, where
    \[
     \begin{aligned} M^*&=\frac{2d(1-q_0)[1+A-A(1-q_0)m]}{\Delta q\,[1+A-A(2-\sigma)m]},\\
     y&=\frac{d[1-(1-q_0)m][A(1-q_0)m-1]}{\Delta q\,m[1+A-A(2-\sigma)m]}\in[0,x).\end{aligned}
    \]
\end{itemize}
\end{proposition}

Let $s^*$ denote the state in which the agent receives $y$, with $s^*=LH$ under RPE and $s^*=LL$ under JPE.

\subsection{Proof of Proposition~\ref{pc:fixed}}\label{pc:proof-fixed}

I use $\Theta(v,u)$ and $\Phi$ from Appendix~\ref{appendix:layer}. Let $f(p)=p-Ap(1-p)$.
By Lemma~\ref{lem:rewrite-coeff} and \eqref{eq:appA_layer},
\begin{equation}\label{pc:diff}
 V_1(v)-V_0(v)=\Delta q\,c(v)
 =\Delta q\int_0^1\Phi(\Theta(v,u))\,du.
\end{equation}
For $B\subseteq\mathcal S$, $\Delta q\,\Phi(B)=f(P_1(B))-f(P_0(B))$. 
Fix $u$ and let $s,r$ be independent draws from $P_a$. With $p=P_a(\Theta(v,u))$,
\[
 \E[\mathbf 1\{v_s>u\}]=\sum_{s:v_s>u}P_a(s)=p,\qquad
 \E|\mathbf 1\{v_s>u\}-\mathbf 1\{v_r>u\}|=2p(1-p)
\]
Integrating over $u\in[0,1]$ gives $\E v_s$ and $\E|v_s-v_r|$, respectively. Substitution in \eqref{pc:utility} gives \eqref{pc:int}:
\begin{equation}\label{pc:int}
 V_a(v)=\int_0^1 f(P_a(\Theta(v,u)))\,du.
\end{equation}

\begin{claim}\label{pc:cl-cap} For $A\ge2$, any optimal share $v=w/M^*$ satisfies
$\max_{s\in\mathcal S}v_s=1/2$.
\end{claim}
\begin{proof}
$v_{LH}\le v_{HH}\le1/2$ and $v_{LL}\le1/2$. If $v_{HL}>1/2$, then $\Theta(v,u)=\{HL\}$ for $1/2\le u<v_{HL}$. Since $P_1(\{HL\})=q_1(1-q_1)\le1/4$ and $(1-q_1)\sigma<1/2$,
\[
 f(P_1(\{HL\}))<0,\qquad
 \Phi(\{HL\})=(1-q_1)[1-A+A(1-q_1)\sigma]<0.
\]
Setting $v_{HL}=1/2$ strictly raises $V_1$ and $V_1-V_0$ by \eqref{pc:diff}--\eqref{pc:int}, contradicting \eqref{pc:opt}. So $\max_{s\in\mathcal S}v_s\le 1/2$.
Finally, $1=\max\{2v_{HH},v_{HL}+v_{LH},2v_{LL}\}\le2\max_s v_s$, we get $\max_{s\in\mathcal S}v_s=1/2$.
\end{proof}

\begin{claim}\label{pc:cl-positive} For $A\ge2$, any optimal share $v$ satisfies
$\forall 0\le u<1/2$, $B=\Theta(v,u)\ne\mathcal S\ \Longrightarrow\ \Phi(B)>0$.
\end{claim}
\begin{proof}
Suppose $\Phi(B)\le0$. By Claim~\ref{pc:cl-cap}, $\max_s v_s=1/2>u$, so $\varnothing\ne B\subsetneq\mathcal S$ and hence $0<P_1(B)<1$. Choose
\[
 0<\epsilon\le\min_{s\in B}v_s-u,\qquad
 w'_s=M^*\big[v_s-\epsilon\mathbf 1\{s\in B\}+\epsilon P_1(B)\big].
\]
For $s\in B$, $r\notin B$, $v_s-\epsilon\ge u\ge v_r\ge0$. Hence $w'\ge0$ preserves the ordering of $w$ and
\[
 |w'_s-w'_r|-|w_s-w_r|=-M^*\epsilon|\mathbf 1\{s\in B\}-\mathbf 1\{r\in B\}|
 \qquad(s,r\in\mathcal S).
\]
For $s,r\stackrel{\mathrm{iid}}{\sim}P_a$, equation~\eqref{pc:utility} gives
\begin{align*}
 V_a(w')-V_a(w)
 &=M^*\epsilon[P_1(B)-P_a(B)+A P_a(B)(1-P_a(B))]\\
 &=M^*\epsilon[P_1(B)-f(P_a(B))].
\end{align*}
\begin{align*}
 V_1(w')-V_0(w')&=V_1(w)-V_0(w)-M^*\epsilon\Delta q\,\Phi(B)\overset{\eqref{pc:ic}}{\ge}d,\\
 V_1(w')&=V_1(w)+M^*\epsilon A P_1(B)[1-P_1(B)]\overset{\eqref{pc:pc}}{>}d.
\end{align*}
Yet $u\le1/2-\epsilon$ implies
\[
 \max\{2w'_{HH},w'_{HL}+w'_{LH},2w'_{LL}\}
 \le2\max_s w'_s\le M^*[1-2\epsilon(1-P_1(B))]<M^*
\]
A contradiction. So we must have $B=\mathcal S$ if $\Phi(B)\le 0$.
\end{proof}

\begin{claim}\label{pc:cl-high} For $A\ge2$, any optimal share $v$ satisfies
$v_{HH}=v_{HL}=1/2$.
\end{claim}
\begin{proof}
By Claim~\ref{pc:cl-cap} and monotonicity, $\max\{v_{HH},v_{HL}\}=1/2$. Also
\[
 \Phi(\{HL\})<0,\qquad
 \Phi(\{HL,LL\})=\Phi(\{HH,LH\})=0.
\]
If $v_{HL}>v_{HH}$, then $\Theta(v,v_{HH})\in\{\{HL\},\{HL,LL\}\}$, contradicting Claim~\ref{pc:cl-positive}.

Suppose $v_{HH}>v_{HL}$. Then $\Theta(v,v_{HL})\in\{\{HH\},\{HH,LH\}\}$. Claim~\ref{pc:cl-positive} implies
\[
 \Theta(v,v_{HL})=\{HH\},\qquad
 \Phi(\{HH\})=q_1[1-A+Aq_1\sigma]>0.
\]
Raise $v_{HL}$ to $1/2$, holding all other shares fixed. This is feasible in $T$. For $v_{HL}\le u<1/2$, $\Theta(v,u)$ changes from $\{HH\}$ to $\{HH,HL\}$. Since $q_0<q_1$,
\begin{align*}
 f(q_1)-f(q_1^2)&=q_1(1-q_1)[1-A+A(q_1+q_1^2)]>0,\\
 \Phi(\{HH,HL\})-\Phi(\{HH\})&=(1-q_1)[1-A+A(1+q_1)\sigma]>0.
\end{align*}
By \eqref{pc:diff} and \eqref{pc:int}, both terms in \eqref{pc:opt} strictly increase, a contradiction.
\end{proof}

For $A\ge2$, Claim~\ref{pc:cl-high} restricts \eqref{pc:opt} to
\begin{equation}\label{pc:restricted}
 T^*=\{v\in T:v_{HH}=v_{HL}=1/2\}.
\end{equation}
For $v\in T^*$ with $V_1(v)>V_0(v)$, $v$ is nonconstant, so $V_1(v)\le\E_{P_1}v_s<1/2$.
Relative to a constant share of $1/2$, the incentive gain per unit of utility lost under effort is
\begin{equation}\label{pc:ratio}
 R(v)\equiv \frac{V_1(v)-V_0(v)}{1/2-V_1(v)}.
\end{equation}
I now rewrite the optimization problem with $R(v)$. 
\begin{claim}\label{pc:cl-program}
For $A\ge2$,
\begin{equation}\label{pc:program}
\displaystyle M^*=\min_{\substack{v\in T^*\\ V_1(v)>V_0(v)}}
 \max\left\{\frac{d}{V_1(v)-V_0(v)},\ 2d\left(1+\frac1{R(v)}\right)\right\}.
\end{equation}
Moreover,
\begin{equation}\label{pc:which}
 \frac{d}{V_1(v)-V_0(v)}\le 2d\left(1+\frac1{R(v)}\right)
 \quad\Longleftrightarrow\quad V_0(v)\le0.
\end{equation}
\end{claim}
\begin{proof}
For any feasible $w=Mv$ with $v\in T^*$, \eqref{pc:ic} gives $M\ge d/[V_1(v)-V_0(v)]$. Also,
\begin{equation}\label{pc:chain}
 \frac M2-d\ \overset{\eqref{pc:pc}}{\ge}\ M\big(\tfrac12-V_1(v)\big)
 \ \overset{\eqref{pc:ic}}{\ge}\ \frac{d\,[1/2-V_1(v)]}{V_1(v)-V_0(v)}
 =\frac d{R(v)}.
\end{equation}
Thus $M^*$ is at least the right side of \eqref{pc:program}. Conversely, fix $v$ in \eqref{pc:program}, let $M$ equal the larger term and set
\begin{equation}\label{pc:construct}
 w_s=\frac M2-\frac{d}{V_1(v)-V_0(v)}\big(\tfrac12-v_s\big),\qquad s\in\mathcal S.
\end{equation}
Since $0<d/[V_1(v)-V_0(v)]\le M$, $w/M\in T^*$ and $2w_{HH}=M$. Equation~\eqref{pc:utility} gives
\[
 V_a(w)=\frac M2-\frac{d\,[1/2-V_a(v)]}{V_1(v)-V_0(v)}.
\]
Thus $V_1(w)-V_0(w)=d$ and $V_1(w)=M/2-d/R(v)\ge d$, proving \eqref{pc:ic} and \eqref{pc:pc}. This establishes \eqref{pc:program}.
Substituting \eqref{pc:ratio} gives $2d(1+1/R(v))=d[1-2V_0(v)]/[V_1(v)-V_0(v)]$, proving \eqref{pc:which}.
\end{proof}
In \eqref{pc:construct}, $v$ determines the relative wage differences. By \eqref{pc:which}, the actual shares $w/M$ coincide with $v$ if and only if $V_0(v)\ge0$.

For $v\in T^*$ and $0\le u<1/2$, define
\[
 t(u)=\Pr(v_s\le u\mid Q_1=L,a_2=1)
 =q_1\mathbf 1\{v_{LH}\le u\}+(1-q_1)\mathbf 1\{v_{LL}\le u\}.
\]
Then $P_a(\Theta(v,u))=1-(1-q_a)t(u)$ and $t(u)\in\{0,q_1,1-q_1,1\}$.

\begin{claim}\label{pc:cl-ratio}
For $A\ge2$,
\begin{equation}\label{pc:bound}
 \max_{\substack{v\in T^*\\ V_1(v)>V_0(v)}}R(v)
 =\frac{\Delta q\,[1+A-A(2-\sigma)m]}{(1-q_1)[1+A-A(1-q_1)m]}.
\end{equation}
A vector $v$ in the domain of \eqref{pc:bound} attains this maximum if and only if $t(u)\in\{0,m\}$ for all $0\le u<1/2$.
\end{claim}
\begin{proof}
By \eqref{pc:diff}--\eqref{pc:int},
\begin{align}
 V_1(v)-V_0(v)&=\int_0^{1/2}\Delta q\,t(u)[1+A-A(2-\sigma)t(u)]\,du,\label{pc:gain}\\
 \tfrac12-V_1(v)&=\int_0^{1/2}(1-q_1)t(u)[1+A-A(1-q_1)t(u)]\,du.\label{pc:loss}
\end{align}
Both integrands vanish at $t=0$. For $0<t\le1$ the second is positive and
\[
 \frac{d}{dt}\left[\frac{\Delta q}{1-q_1}
 \frac{1+A-A(2-\sigma)t}{1+A-A(1-q_1)t}\right]
 =-\frac{\Delta q\, A(1+A)(1-q_0)}{(1-q_1)[1+A-A(1-q_1)t]^2}<0.
\]
The ratio of integrands attains its maximum at $t=m$, the right side of \eqref{pc:bound}. Integrating gives the same bound on $R(v)$. If $t(u)>m$ anywhere, the inequality is strict on an interval of positive length. Setting $v_{s^*}=0$ and $v_s=1/2$ for $s\ne s^*$ as in Proposition~\ref{pc:fixed} gives $t(u)\equiv m$ and
\[
 V_1(v)-V_0(v)=\tfrac12\Delta q\,m[1+A-A(2-\sigma)m]>0.\qedhere
\]
\end{proof}

Now I prove Proposition~\ref{pc:fixed}.
\begin{proof}
Since $(1-q_0)m\le1/2$, $A\ge\bar A$ implies $A\ge2$. By \eqref{pc:program} and \eqref{pc:bound},
\begin{equation}\label{pc:lower}
\begin{aligned}
 M^*&\ge 2d\left(1+\frac{(1-q_1)[1+A-A(1-q_1)m]}{\Delta q\,[1+A-A(2-\sigma)m]}\right)\\
 &=\frac{2d(1-q_0)[1+A-A(1-q_0)m]}{\Delta q\,[1+A-A(2-\sigma)m]}.
\end{aligned}
\end{equation}
Take $v_{s^*}=0$ and $v_s=1/2$ for $s\ne s^*$. For each $s^*$ in Proposition~\ref{pc:fixed},
\[
 P_a(s^*)=(1-q_a)
 \begin{cases}q_1,&s^*=LH,\\1-q_1,&s^*=LL\end{cases}
 =(1-q_a)m.
\]
Thus $t(u)\equiv m$ and
\[
 V_0(v)=\tfrac12[1-(1-q_0)m][1-A(1-q_0)m]\le0.
\]
By \eqref{pc:which}, the second term in \eqref{pc:program} is weakly larger. This $v$ attains \eqref{pc:bound}, so \eqref{pc:lower} binds. Substituting into \eqref{pc:construct} gives $w_s=x=M^*/2$ for $s\ne s^*$ and
\[
 w_{s^*}=x-\frac{d}{\Delta q\,m[1+A-A(2-\sigma)m]}
 =\frac{d[1-(1-q_0)m][A(1-q_0)m-1]}{\Delta q\,m[1+A-A(2-\sigma)m]}=y.
\]

Conversely, let $v=w/M^*$ be the actual shares of any optimum. Equality in \eqref{pc:lower} forces equality in \eqref{pc:chain} and \eqref{pc:bound}. Thus \eqref{pc:ic} and \eqref{pc:pc} bind and $t(u)\in\{0,m\}$. By \eqref{pc:gain}, $t\not\equiv0$. Since $t(u)=1$ whenever $\max\{v_{LH},v_{LL}\}\le u<1/2$, exactly one share is below $1/2$. Thus
\[
 v_{LH}<1/2\ \Longrightarrow\ q_1=m,\qquad
 v_{LL}<1/2\ \Longrightarrow\ 1-q_1=m.
\]
For each admissible $s^*$, \eqref{pc:gain} and binding \eqref{pc:ic} uniquely determine the lower wage $y=w_{s^*}$ by
\[
 d=(x-y)\Delta q\,m[1+A-A(2-\sigma)m].\qedhere
\]
\end{proof}

\printbibliography

\end{document}